\pdfoutput=1
\documentclass[11pt,a4paper]{article}
\usepackage[T1]{fontenc}
\usepackage[utf8]{inputenc}
\usepackage{lmodern}
\usepackage{textcomp}
\usepackage{amsmath,amssymb}
\usepackage[margin=25mm]{geometry}
\usepackage{setspace}
\usepackage{graphicx}
\usepackage{float}
\usepackage{needspace}
\usepackage{longtable,booktabs,array,calc}
\usepackage[font={small,stretch=1.0},labelformat=empty]{caption}
\usepackage{microtype}
\usepackage{xurl}
\usepackage[hidelinks]{hyperref}
\usepackage{newunicodechar}
\providecommand{\tightlist}{\setlength{\itemsep}{0pt}\setlength{\parskip}{0pt}}
\newunicodechar{−}{\ensuremath{-}}
\newunicodechar{×}{\ensuremath{\times}}
\newunicodechar{≈}{\ensuremath{\approx}}
\newunicodechar{≤}{\ensuremath{\le}}
\newunicodechar{≥}{\ensuremath{\ge}}
\newunicodechar{±}{\ensuremath{\pm}}
\newunicodechar{→}{\ensuremath{\rightarrow}}
\newunicodechar{·}{\ensuremath{\cdot}}
\newunicodechar{∈}{\ensuremath{\in}}
\newunicodechar{′}{\ensuremath{'}}
\newunicodechar{∞}{\ensuremath{\infty}}
\newunicodechar{≠}{\ensuremath{\neq}}
\newunicodechar{α}{\ensuremath{\alpha}}
\newunicodechar{β}{\ensuremath{\beta}}
\newunicodechar{γ}{\ensuremath{\gamma}}
\newunicodechar{δ}{\ensuremath{\delta}}
\newunicodechar{ε}{\ensuremath{\varepsilon}}
\newunicodechar{ζ}{\ensuremath{\zeta}}
\newunicodechar{η}{\ensuremath{\eta}}
\newunicodechar{θ}{\ensuremath{\theta}}
\newunicodechar{ι}{\ensuremath{\iota}}
\newunicodechar{κ}{\ensuremath{\kappa}}
\newunicodechar{λ}{\ensuremath{\lambda}}
\newunicodechar{μ}{\ensuremath{\mu}}
\newunicodechar{ν}{\ensuremath{\nu}}
\newunicodechar{ξ}{\ensuremath{\xi}}
\newunicodechar{π}{\ensuremath{\pi}}
\newunicodechar{ρ}{\ensuremath{\rho}}
\newunicodechar{σ}{\ensuremath{\sigma}}
\newunicodechar{τ}{\ensuremath{\tau}}
\newunicodechar{υ}{\ensuremath{\upsilon}}
\newunicodechar{φ}{\ensuremath{\varphi}}
\newunicodechar{χ}{\ensuremath{\chi}}
\newunicodechar{ψ}{\ensuremath{\psi}}
\newunicodechar{ω}{\ensuremath{\omega}}
\newunicodechar{Γ}{\ensuremath{\Gamma}}
\newunicodechar{Δ}{\ensuremath{\Delta}}
\newunicodechar{Θ}{\ensuremath{\Theta}}
\newunicodechar{Λ}{\ensuremath{\Lambda}}
\newunicodechar{Ξ}{\ensuremath{\Xi}}
\newunicodechar{Π}{\ensuremath{\Pi}}
\newunicodechar{Σ}{\ensuremath{\Sigma}}
\newunicodechar{Φ}{\ensuremath{\Phi}}
\newunicodechar{Ψ}{\ensuremath{\Psi}}
\newunicodechar{Ω}{\ensuremath{\Omega}}
\newunicodechar{⁻}{\textsuperscript{\textminus}}
\newunicodechar{⁰}{\textsuperscript{0}}
\newunicodechar{¹}{\textsuperscript{1}}
\newunicodechar{²}{\textsuperscript{2}}
\newunicodechar{³}{\textsuperscript{3}}
\newunicodechar{⁴}{\textsuperscript{4}}
\newunicodechar{⁵}{\textsuperscript{5}}
\newunicodechar{⁶}{\textsuperscript{6}}
\newunicodechar{⁷}{\textsuperscript{7}}
\newunicodechar{⁸}{\textsuperscript{8}}
\newunicodechar{⁹}{\textsuperscript{9}}
\newunicodechar{µ}{\textmu}

\begin{document}
\begin{center}
{\Large\bfseries Quantum machine learning for breast imaging: comparative benchmarks and resource estimates for amplitude encoding\par}
\vspace{1.2em}
{\large Rana Saad, Achraf Toufah and Moulay Youssef El Hafidi$^{*}$\par}
\vspace{0.6em}
{\small Qanary Inc., 1111B South Governors Avenue, \#24429, Dover, Delaware 19904, United States\\
$^{*}$Corresponding author: \href{mailto:myelhafidi@qanary.net}{myelhafidi@qanary.net}\par}
\end{center}
\vspace{0.6em}
{\small\setstretch{1.0}
\noindent\textbf{ORCID:} R. Saad 0009-0005-5806-2604; A. Toufah 0009-0006-6802-3905; M. Y. El Hafidi 0000-0001-7413-3293\par\smallskip
\par}
\begin{abstract}
Whether quantum machine learning brings a useful inductive bias to breast imaging is an open question, and the cost of loading images into circuits is rarely quantified. We compared variational quantum heads with matched classical heads on three tasks, simulating every quantum model exactly: Breast Imaging Reporting and Data System (BI-RADS) assessment on the Curated Breast Imaging Subset of the Digital Database for Screening Mammography (CBIS-DDSM; two seeds), multimodal malignancy classification on the 2023 Radiological Society of North America screening mammography dataset (RSNA-2023; 20 paired seeds), and a matched-budget replication on BreastMNIST. Amplitude-encoding circuits were transpiled to a superconducting backend model at five image sizes up to 32×32 pixels, and the fitted depth law extrapolated to clinical resolutions. Over two seeds, a hybrid quantum head differed from a classical head by +0.015 in quadratic weighted kappa and −0.016 in macro-averaged area under the receiver operating characteristic curve (AUROC), descriptive, untested means. No difference in AUROC was detected between a variational fusion head and a parameter-matched classical head (−0.0063, 95\% confidence interval −0.0132 to +0.0006). In a matched-budget replication of a recently reported 57-parameter quantum convolutional network, a 50-parameter classical control led at every training size. Amplitude encoding makes every readout a quadratic form of the input, whatever circuit follows. Transpiled depth grew by about 8.3 per pixel, which places mammographic resolutions 136 to 5,655 times beyond an assumed executable depth of \(10^{4}\). For amplitude-encoded models in mammography, efficient image encoding, rather than the circuit, is the key design challenge.
\end{abstract}
\clearpage
\hypertarget{introduction}{%
\section{1. Introduction}\label{introduction}}

Breast cancer screening produces far more images than expert annotations, and the categories that matter most clinically are those with the fewest labelled examples. Data efficiency is therefore central to mammography artificial intelligence, and whether quantum machine learning contributes to it is an open question.

Theory has established generalisation bounds for quantum models trained on few data (Caro et al., 2022) and learning separations when quantum data are available from a quantum memory (Huang et al., 2022), and applications to biomedical data are emerging (Gupta et al., 2025; Thakur et al., 2025). These results concern settings that differ from classical clinical images, so matched tests on breast data are needed; the Related work subsection reviews them.

The objective of this study is to measure what a variational quantum head adds to a model whose other parts stay the same. On breast-imaging tasks we replace the classical decision head of a model by a quantum one, keep the trunk architecture, the inputs, the splits and the seeds, and compare accuracy and generalisation gap; training settings that differ between the heads are named (Section 2.1). We then ask which functions these circuits can represent, and what it would cost in circuit depth to encode the image itself.

Three points frame the study.

\begin{enumerate}
\def\labelenumi{\arabic{enumi}.}
\tightlist
\item
  \textbf{The question is one of inductive bias.} At 8--12 qubits with logarithmic depth the circuits are classically simulable, and every result reported here is an exact classical statevector simulation; the question is whether a quantum function class brings a useful inductive bias to clinical images.
\item
  \textbf{Variational heads complement kernel methods.} A sample-efficiency study of a quantum fidelity kernel built on the ZZ feature map (Havlíček et al., 2019), on the Wisconsin Diagnostic Breast Cancer data (Street et al., 1993), found that bandwidth tuning recovered most of the performance by moving the kernel away from its concentration limit, and that the gap to tuned classical models narrowed as the training set grew (−0.014 AUC at N = 300) (Saad et al., 2026). The present study turns to trained variational heads.
\item
  \textbf{The comparisons concern accuracy.} The heads are compared on accuracy at a fixed input, following published attribution practice for quantum models (Duong et al., 2026; Hashmi et al., 2026); the cost of loading data into circuits (Aaronson, 2015; Biamonte et al., 2017) is examined separately, for images, by the resource analysis.
\end{enumerate}

This paper adds a modality-specific design analysis. Amplitude encoding of an image is the step at which a mammogram meets a circuit, and its transpiled depth grows linearly in the pixel count (Anthony et al., 2026a; Plesch and Brukner, 2011). Setting that growth against the resolution at which a lesion remains detectable gives a quantitative design boundary for one modality and one model family.

We position the work within the framework of Lanes et al.~(2025), a proposed functional definition rather than a standard. Its criterion (ii) asks for comparison against the best classical methods, which is what the matched comparisons provide.

The paper makes four contributions.

\begin{enumerate}
\def\labelenumi{\arabic{enumi}.}
\tightlist
\item
  A depth-versus-resolution analysis on real mammogram dimensions, cross-checked against a reported transpilation of a full quantum convolutional network (Anthony et al., 2026a), which identifies efficient input encoding as the key design challenge for amplitude-encoded circuits in mammography.
\item
  Three matched, paired comparisons of variational and classical heads on clinical breast tasks: ordinal BI-RADS assessment, multimodal malignancy classification and a small-data benchmark.
\item
  A matched-budget replication of a recently reported quantum convolutional network (Anthony et al., 2026a) with classical controls, which identifies what drives parameter efficiency at about 50 parameters and gives future quantum architectures a reproducible reference.
\item
  An exact description of what the compared circuits can represent: with amplitude encoding every readout is a quadratic form of the input, so the encoding fixes the function class, and the entangling layout decides which features can interact.
\end{enumerate}

\hypertarget{related-work}{%
\subsection{1.1 Related work}\label{related-work}}

\textbf{Hybrid quantum--classical models.} Variational quantum classifiers train an encoding circuit by classical optimisation (Benedetti et al., 2019; Havlíček et al., 2019; Mitarai et al., 2018; Schuld et al., 2020), and data re-uploading enlarges their function class (Pérez-Salinas et al., 2020; Schuld et al., 2021). In quantum transfer learning, a pretrained network compresses an image to a few features for a dressed circuit (Mari et al., 2020), a design applied to mammograms (Azevedo et al., 2022; Xie et al., 2025). Hybrid designs have been analysed by isolating the circuit's contribution (Kölle et al., 2024) and by comparing variational heads with size-matched classical controls on frozen and fine-tuned backbones, where fine-tuning brought the variational head close to its control (Duong et al., 2026). The BI-RADS head-swap (Arm I) and the multimodal fusion head (Arm M) swap the head after the same trunk architecture, and Arm M matches the classical head's parameter count.

\textbf{Quantum convolutional networks.} These networks use a number of parameters logarithmic in system size (Cong et al., 2019), avoid barren plateaus (Pesah et al., 2021) and have been benchmarked against convolutional networks of similar size (Hur et al., 2022); classical surrogates reproduce their accuracy on image benchmarks (Bermejo et al., 2026). On BreastMNIST, small quantum convolutional models were reported ahead of convolutional networks of equivalent architecture or size (Matondo-Mvula and Elleithy, 2024; Simen et al., 2024; Yurtseven, 2026). Anthony et al.~(2026a) compared a 57-parameter network on BreastMNIST with matched and unconstrained convolutional networks and standard classical models, and identified data encoding as the binding constraint; their training logs are public (Anthony et al., 2026b). The matched-budget replication (Arm R) re-implements that network under its protocol and adds matched-budget controls, one without a learned feature extractor.

\textbf{Trainability and generalisation from few data.} Randomly initialised circuits can have exponentially vanishing gradients (McClean et al., 2018), which in shallow circuits depend on the locality of the observable (Cerezo et al., 2021) and are tied to exponential concentration (Larocca et al., 2025); architectures that avoid them often admit efficient classical simulation (Cerezo et al., 2025). Kernel values concentrate likewise, which bandwidth tuning counteracts (Shaydulin and Wild, 2022; Thanasilp et al., 2024). Generalisation bounds grow with the number of trainable gates (Caro et al., 2022), but quantum models can fit random labels, so uniform bounds do not explain their generalisation (Gil-Fuster et al., 2024), and data can make classical models competitive (Huang et al., 2021). The circuits here are simulated exactly, and in Arm I the generalisation gap is measured.

\textbf{Encoding images into quantum states.} Exact state preparation needs CNOT gates in proportion to the number of amplitudes (Iten et al., 2016; Möttönen et al., 2005; Plesch and Brukner, 2011; Shende et al., 2006), so the depth of amplitude encoding grows with pixel count. Depth falls below this only with ancilla qubits (Araujo et al., 2021; Zhang et al., 2022) or approximate preparation (Green and Wang, 2026; Jobst et al., 2024; Nakaji et al., 2022), which complex images limit through their entanglement (Lu et al., 2025). FRQI and NEQR store intensities in angles or basis states (Le et al., 2011; Zhang et al., 2013), QPIE in amplitudes (Yao et al., 2017), FRQI-type preparation can use a number of gates linear in pixel count (Amankwah et al., 2022), and angle encoding needs one qubit per feature (LaRose and Coyle, 2020). Encoding depth has been compared across image sizes (Lisnichenko and Protasov, 2023), and amplitude and angle encodings have been transpiled up to 512×512 pixels (Anthony et al., 2026a). The resolution analysis extrapolates exact amplitude encoding to mammographic sizes; approximate encodings are not tested.

\textbf{Data loading and hardware budgets.} Efficient loading of classical data is a central design question for quantum algorithms (Aaronson, 2015; Biamonte et al., 2017); quantum random access memory is one route (Giovannetti et al., 2008), and the per-access costs of its active designs have been analysed (Jaques and Rattew, 2025). The largest published executions run a few thousand two-qubit gates (Haghshenas et al., 2026; Kim et al., 2023; Robledo-Moreno et al., 2025). They report two-qubit counts, whereas the resolution analysis assumes a total transpiled depth of \(10^{4}\), so the comparison is indicative.

\textbf{Quantum machine learning on medical and breast images.} Reviews describe proof-of-concept quantum classifiers for medical images (Flöther, 2023), and a systematic review calls for evaluations beyond ideal simulation with reporting of uncertainty (Gupta et al., 2025). Quantum models have been applied to compressed mammograms (Deng and Kalgaonkar, 2026), to tomosynthesis features (Aswiga et al., 2024) and to MedMNIST images on superconducting hardware (Landman et al., 2022; Singh et al., 2026). On frozen ResNet features of BreastMNIST, matched classical controls (Huang et al., 2026) and leakage-controlled kernel benchmarks (Hashmi et al., 2026) have set the standard of comparison. A hybrid histopathology--clinical model used synthetic clinical inputs (Ramudu et al., 2026). Arms I and M make matched head-swaps on mammography.

\textbf{Mammography deep learning, data and fusion.} Screening models have been developed on large labelled corpora (McKinney et al., 2020; Wu et al., 2020), and BI-RADS categories have been predicted from mammogram patches (Tsai et al., 2022). CBIS-DDSM provides regions of interest with BI-RADS assessments (Lee et al., 2017; Sawyer-Lee et al., 2016) and VinDr-Mammo finding-level boxes under a signed data use agreement (Nguyen et al., 2023); an open screening dataset was released for a cancer-detection challenge (Carr et al., 2022; Trivedi et al., 2026), and BreastMNIST derives from a breast-ultrasound dataset (Al-Dhabyani et al., 2020; Yang et al., 2023). ImageNet-pretrained residual networks (He et al., 2016; Russakovsky et al., 2015) are trunks in several of these studies (Azevedo et al., 2022; Shen et al., 2019). Fusion of images and records is early, joint or late, with single-modality baselines recommended (Huang et al., 2020), and it has been reported in mammography (Akselrod-Ballin et al., 2019; Yala et al., 2019). Arm I partly fine-tunes a ResNet50 trunk on CBIS-DDSM, and Arm M includes imaging-only and clinical-only arms.

\textbf{Ordinal classification and its metrics.} BI-RADS categories are ordered, and interobserver agreement on the final assessment is limited (Berg et al., 2000). Ordinal methods replace a K-class problem by K−1 threshold problems (Frank and Hall, 2001), learned jointly by deep networks (Niu et al., 2016) and kept rank-consistent by shared weights (Cao et al., 2020) or conditional training subsets (Shi et al., 2023). For BI-RADS classification, some ordinal losses improved on cross-entropy over five seeds, whereas CORN did not differ significantly from it in AUROC (Litvinov et al., 2026). Weighted kappa credits partial agreement (Cohen, 1968) but depends on prevalence, rater bias (Byrt et al., 1993) and the number of categories (Brenner and Kliebsch, 1996). The CORN output of Arm I belongs to this family; kappa values are compared between heads within each task.

\textbf{Image resolution and lesion detectability.} Detection of subtle microcalcifications depends on pixel size near native detector resolution: digitising films at a tenth of a millimetre reduced detectability (Chan et al., 1987), a computer-aided detector lost accuracy as pixels grew and below nine bits (Chan et al., 1994), and finer pixels outperformed coarser ones (Suryanarayanan et al., 2007), although a tenth of a millimetre has also been judged adequate for diagnosis and characterisation (Chan et al., 2001; Karssemeijer et al., 1993). An ideal detector needs 12 bits in a physical model (Maidment et al., 1993), and coarser resampling lowered deep-learning AUC on CBIS-DDSM (Quintana et al., 2023). Detectability is defined by a task, a population, an observer and a figure of merit (He and Park, 2013); channelized Hotelling observers compute it (Barrett et al., 1993), the Rose model holds only under narrow conditions (Burgess, 1999), and an open in-silico trial read images with model observers (Badano et al., 2018). The resolution analysis instead concerns whole-image matrices of a few hundred pixels per side.

\textbf{Benchmarking and reporting.} Large quantum-kernel benchmarks set the standard of comparison against tuned classical baselines (Schnabel and Roth, 2025; Tripathi et al., 2026). Poorly chosen baselines can mislead (Varoquaux and Cheplygina, 2022), results vary most with data sampling (Bouthillier et al., 2021), and small test sets carry wide error bars (Varoquaux, 2018). Power analysis fixes the smallest detectable effect in advance (Card et al., 2020; Obuchowski, 1998; Tripathi et al., 2026); a non-significant difference is not equivalence (Altman and Bland, 1995), which needs a pre-specified margin (Schuirmann, 1987). CLAIM, TRIPOD+AI and REFORMS set reporting standards (Collins et al., 2024; Kapoor et al., 2024; Tejani et al., 2024). Arms M and R use paired seeds and matched controls; with no minimum detectable effect fixed, their parity results mean that no difference was detected.

\textbf{The gaps this study addresses.} Matched quantum and classical heads have been compared on frozen features of BreastMNIST and on brain MRI (Duong et al., 2026; Hashmi et al., 2026; Huang et al., 2026); Arms I and M carry this comparison to mammography, for ordinal BI-RADS assessment and for image-and-record fusion with 20 paired seeds. The quantum convolutional network of Anthony et al.~(2026a) was compared with convolutional networks of similar size; Arm R repeats it under its own protocol and adds a linear control with fewer parameters and no learned features. Transpiled encoding circuits were reported up to 512×512 pixels (Anthony et al., 2026a); the resolution analysis fits a depth law, applies it to the dimensions of clinical mammograms and sets it against the resolution at which a lesion remains detectable. Section 3.6 adds what accuracy alone does not show: the function class of the compared circuits and the features that their entangling layout lets interact.

\hypertarget{materials-and-methods}{%
\section{2. Materials and methods}\label{materials-and-methods}}

\hypertarget{arm-i-hybrid-quantum-head-against-a-classical-head-on-bi-rads}{%
\subsection{2.1 Arm I: hybrid quantum head against a classical head on BI-RADS}\label{arm-i-hybrid-quantum-head-against-a-classical-head-on-bi-rads}}

\textbf{Task.} Ordinal assessment in the Breast Imaging Reporting and Data System (BI-RADS) (D'Orsi et al., 2013), on the categories 0, 2, 3, 4 and 5 in this order. BI-RADS 0, an incomplete assessment, stands at the lower end although it is not a step of the scale; this affects the kappa values of both heads. The categories are modelled as K−1 cumulative binary sub-problems (Cao et al., 2020; Frank and Hall, 2001; Niu et al., 2016) and, in a second output, as classes under a cross-entropy loss. One model per run was trained on masses and calcifications together and scored three times: on the mass rows, on the calcification rows and on both (pooled). These three scorings are called tasks below.

\textbf{Data and splits.} CBIS-DDSM, the Curated Breast Imaging Subset of the Digital Database for Screening Mammography (Lee et al., 2017; Sawyer-Lee et al., 2016), was selected because it is the only openly licensed set providing lesion-level regions of interest, separate mass and calcification populations, a recorded BI-RADS assessment per lesion, patient identifiers for patient-level splitting, and a licence permitting a reviewer to re-run the study. Each of the 3,568 rows of its description files is one lesion in one view. Three rows with BI-RADS 1 and 347 rows without a usable region of interest were left out, which leaves 3,218 rows from 1,429 patients. The second group is uneven: it holds 332 of the 1,872 calcification rows, among them 319 of the 326 rows of the official calcification test list, and 15 of the 1,693 mass rows; the reason is not recorded. The split is by patient (the \texttt{patient\_id} field of these files). One held-out test set, 15\% of the patients drawn with seed 42, serves all runs: 462 rows from 215 patients, of which 233 mass rows from 126 patients and 229 calcification rows from 97. Another 347 rows from 146 patients serve for validation in all runs. The training sets hold 10, 20, 40, 60, 80 and 100\% of the remaining 1,068 patients, 222 to 2,409 rows, and below 100\% they are drawn anew for each fraction and seed. Both heads of a pair were given the same crops and the same training, validation and test rows.

\textbf{Image crops.} The program of the trials stored each crop under lesion type, patient and abnormality number, without breast side or view, so rows that agree in these three entries share one crop. The 3,218 rows therefore show 1,727 different crops, 955 of masses and 772 of calcifications, and 1,491 rows show the crop of another row: in most cases the other view of the same lesion, while 132 crops stand for rows of both breasts (481 rows). The 233 mass rows of the test set show 136 different crops, 9 of which stand for rows with different BI-RADS categories (23 rows); the 229 calcification rows show 120, 3 of them for rows with different categories (6 rows). Each crop belongs to one patient, so training and test data do not mix, and both heads received the same crops.

\textbf{Trials.} Both trials follow one design on the same training rows and use ordinal decoders, rules that turn the outputs of a model into a category. Trial 1 is the paired head-swap with the generalisation gap measured directly: its training score covers the rows used for training. Its decoders were based on the cross-entropy or the CORN output (Shi et al., 2023); the result file does not say which run used which. Trial 2 is a new training, whose models replaced those of trial 1 under the same file names, so everything read from stored files below describes trial 2. For each run the decoder with the highest macro-F1 on the validation rows was taken. The candidates read the cross-entropy output, the CORN output or a blend of the two, directly or by the lowest expected cost with one of five exponents, with or without a step named edge rescue, which has two thresholds and whose exact definition is not recorded. The 24 runs use 13 of these rules, 12 of them with edge rescue, and in none of the 12 pairs do the two heads have the same rule. The macro-AUROC is computed from the output of the decoder. The training score of trial 2 covers all 2,409 training rows at every fraction.

\textbf{Seeds.} Two seeds, 42 and 43, set the draw of the training patients and the start values, so the Arm I comparisons are descriptive.

\textbf{Quantum head.} The quantum head is a convolution-and-pooling circuit (Cong et al., 2019), designed at 8--12 qubits with logarithmic depth and placed after a 23.5 M-parameter ResNet50 (He et al., 2016) trunk (Mari et al., 2020; Pesah et al., 2021). The program of the trials is not archived. Qubits, stages, readout, layer sizes and training settings are taken from the stored checkpoints of trial 2, and the gates from an archived notebook of the same series. Amplitude embedding writes the 2,048 trunk features on 11 qubits (LaRose and Coyle, 2020; Schuld et al., 2020); three stages with 11 → 6 → 3 → 2 active qubits follow, with 45 two-qubit gates per forward pass before transpilation and 12 trainable angles; and all 11 qubits are read out, whereas the notebook reads out only the two that stay active. Trial 1 used the same circuit and readout; its models were overwritten, so this rests on the statement of the author who ran it. All runs are exact classical statevector simulations. Transpiled depth was not recorded for these runs; the depth figures of the resolution analysis come from the transpilations of Arm R.

\textbf{Classical head and output layers.} In trial 2 the classical arm has a small convolution network in the place of the circuit. It treats the trunk features as a one-dimensional signal and has three convolutions (16, 16 and 1 channels, kernel sizes 7, 5 and 3) with normalisation layers, 1,527 trainable parameters in all. Both heads give 11 values. Behind them both arms have the same three blocks of classical output layers with 14,539 parameters: one for the four ordinal sub-problems, one for the five classes and one for the lesion type, mass or calcification. Outside the trunk the quantum arm thus has 14,551 trainable parameters, 12 of them in the circuit, and the classical arm 16,066 (Supplementary Table 6). The classical head of trial 1 is not recorded separately. The archived notebook, written for the mass task alone, has another classical head, a perceptron with 131,396 parameters.

\textbf{Training.} The trunk starts from ImageNet-pretrained weights (Russakovsky et al., 2015) and is partly fine-tuned in both arms (Tajbakhsh et al., 2016): the stem, layer1 and layer2 are frozen, and layer3 and layer4 are trained at a learning rate of \(2\times10^{-5}\) jointly with each head. These settings come from earlier tuning runs of the classical baseline, in which held-out test scores were looked at as well. In trial 2 the circuit was trained at a learning rate of \(2\times10^{-3}\) and the classical layers at \(10^{-3}\), for at most 24 epochs; a run stopped after nine epochs without improvement, and the model of the epoch with the highest macro-F1 on the validation rows was kept. \textbf{Three settings differ between the two arms of trial 2:} the exponent of the class-balanced sampling (1.0 in the quantum arm, 0.7 in the classical arm), the label smoothing (0 and 0.03) and the weight of the cross-entropy loss (0.45 and 0.25). A difference between the arms can therefore stem from these settings as well as from the head. For trial 1 the settings are not recorded.

\textbf{Aggregation.} The 48 runs (2 arms × 6 fractions × 2 seeds × 2 trials), each scored on three tasks, give 144 arm-cells. They are reported at two aggregation levels, 36 seed-averaged cells and 72 per-seed cells of paired differences, both computed from the released result files by a released aggregation script. The cells of one run are not independent, because its pooled score covers the rows of its mass and calcification scores.

\hypertarget{arm-m-variational-fusion-head-versus-a-parameter-matched-classical-head}{%
\subsection{2.2 Arm M: variational fusion head versus a parameter-matched classical head}\label{arm-m-variational-fusion-head-versus-a-parameter-matched-classical-head}}

\textbf{Architecture.} A ResNet18 (He et al., 2016) image encoder and a linear encoder of the clinical fields are fused to an 8-dimensional latent, which feeds one of two heads: a classical multilayer perceptron or a data-reuploading variational classifier (Pérez-Salinas et al., 2020), parameter-matched at approximately 81 trainable parameters each, after an approximately 11 M-parameter trunk (Huang et al., 2020; Huang et al., 2026; Schuld et al., 2021). The schematic is Supplementary Figure 1. By the notes of the trials, the mammograms were reduced to 224 pixels, and features were stored before the 20-seed sweep to save time. The records differ on what was stored. An analysis of the sweep of 6 September 2026 concludes that it was the eight fused values, in which case the clinical encoder and the fusion layer kept their start values for both heads; another report names the ResNet18 features only. We consider the first account the more likely one. The initialisation of the trunk is not recorded. All runs are exact classical statevector simulations with the default.qubit device of PennyLane (Bergholm et al., 2022).

\textbf{Data.} The Screening Mammography Breast Cancer Detection dataset of the Radiological Society of North America (RSNA-2023) (Carr et al., 2022; Trivedi et al., 2026), approximately 11,900 patients and approximately 54,700 images, with age, density, BI-RADS, implant and a binary site identifier as clinical fields and a biopsy-confirmed cancer label on approximately 2\% of images. The task is named \textbf{multimodal malignancy classification}, not future-risk prediction: RSNA-2023 carries no longitudinal follow-up labels (Yala et al., 2019). The splits of the 20-seed sweep were made by patient. Every sensitivity and recall reported for its 20 seeds is a multiple of 1/153, as are those of the two pilot trials, so each test set held 153 positive cases.

\textbf{Metrics, chosen for the prevalence.} Area under the receiver operating characteristic curve (AUROC), area under the precision--recall curve (AUPRC), sensitivity at 90\% specificity and Brier --- not accuracy, which reads approximately 98\% for a model that predicts ``no cancer'' for every image. The scoring unit is not recorded in the archived outputs; the positive rate of the single-seed trial's test set (0.019) is consistent with scoring per image. F1, precision and recall are reported at the default 0.5 threshold and are descriptive only, because 0.5 is not a clinically meaningful operating point at 2\% prevalence.

\textbf{Seeds: 20, namely 42 to 61}, paired per seed. By the analysis of 6 September 2026, the seed set the split of the data as well as the start values; the equal number of positive cases in all test sets speaks for one fixed test set. Which model of a run was tested is not recorded. Paired statistics were computed from the per-seed results, and the values reported here are taken from the sweep's summary tables. Because absolute performance varied between runs of this benchmark, the paired differences are the quantities of interest.

\textbf{Modality ablation.} Three arms at 20 seeds, imaging only, clinical only and fused, because a head-swap alone does not test whether fusion adds information (Huang et al., 2020).

\hypertarget{arm-r-matched-budget-replication-and-the-resolution-measurement}{%
\subsection{2.3 Arm R: matched-budget replication and the resolution measurement}\label{arm-r-matched-budget-replication-and-the-resolution-measurement}}

\textbf{Replication.} The quantum convolutional network of Anthony et al.~(2026a) was re-implemented from its description: 10 qubits, amplitude (QPIE; Yao et al., 2017) encoding of the zero-padded 784 → 1024 vector, three convolution-plus-pooling stages reducing the register 10 → 5 → 3 → 2, and a fully parameterised SU(4) dense block, with 57 parameters. The convolution of the original acts on all neighbouring qubit pairs of a stage in two sweeps. The study does not list the pairs; among the layouts we counted, only an open chain of neighbours gives the 51 gates and the depth of 23 stated for its six-qubit circuit, and at ten qubits this chain has 54 two-qubit gates. A first version of our program coupled the separate pairs of a stage only: the same 57 parameters, because the pairs of a stage share their angles, but 33 two-qubit gates. The runs with the published layout were added on 27 December 2026 by rules written before them; the same job also repeated the first version and gave all of its archived accuracies again. The published layout is the replication reported here; the first one stands beside it. The protocol follows the original study: a fixed class-balanced 84-image test set so that accuracy equals balanced accuracy, stratified training draws at N ∈ \{20, 40, 80, 160, 294\}, 20 repetitions, and for the networks Adam at a learning rate of 0.01 with cosine decay over 100 epochs. Every arm uses identical per-repetition splits. The quantum network receives images of unit norm, as amplitude encoding requires, and the classical arms pixel values between 0 and 1. At N = 294 every repetition contains all 147 malignant training images, so the repetitions differ only in the benign images and the start values.

\textbf{Controls.} Besides the architecture-matched CNN (Anthony et al., 2026a; Hur et al., 2022), re-implemented here with 56 parameters (57 in the original), three classical arms were run. A fixed 4×4 average pool, a transform with zero learned parameters, reduces 28×28 to 49 features, followed by logistic regression on those: 49 weights plus 1 bias, \textbf{50 trainable parameters, fewer than the quantum network and with no learned feature extractor}, which makes it a stricter test than matching. Principal component analysis (PCA) of the training images plus logistic regression uses 56 components, or one fewer than the number of training images where that is smaller, which gives 57 parameters (20 at N = 20 and 40 at N = 40), with the basis not counted. Both logistic regressions carry an L2 penalty (C = 1). An unconstrained CNN with 25,633 parameters (1→16→32→64 convolutions with GroupNorm, max-pooling and a 64→32→1 head, following the architecture described by Anthony et al.~(2026a), whose two-class output gives 25,666 parameters) is reported as a further arm.

\textbf{Benchmark.} BreastMNIST (Yang et al., 2023, 2024) is 28×28 breast ultrasound derived from the Breast Ultrasound Images dataset (Al-Dhabyani et al., 2020), used here as a small-data benchmark rather than as a proxy for mammography (Doerrich et al., 2025).

\textbf{Resolution measurement.} Amplitude-encoding circuits were transpiled in Qiskit 2.5.2 (Javadi-Abhari et al., 2024; Treinish et al., 2026) to the IBM FakeKyiv backend model of qiskit-ibm-runtime 0.49.0 (optimisation level 1, transpiler seed 7) at five sizes from 2×2 to 32×32, and the depth law was fitted by least squares through the origin, with a fit including an intercept as a check. The released files contain the measured depths; the script that built and transpiled the circuits is not part of the release, so the state-preparation routine is not recorded (the exact routines of Qiskit and PennyLane follow Iten et al.~(2016) and Möttönen et al.~(2005), respectively). The law was compared with the transpiled depth that Anthony et al.~(2026a) report for their full network at 512×512 and applied to mammogram dimensions measured from a DICOM header survey of 2,996 files of a proprietary corpus. The resulting requirements were set against a separate, unpublished input-integrity measurement, in which simulated microcalcifications were inserted into 12-bit acquisitions and the detectability index \(d'\) was computed for the native images, for windowed 8-bit conversions and for 8-bit downsamples to 860 × 1,024 and 371 × 442 pixels; its observer model and image counts are not reported here.

\hypertarget{circuits}{%
\subsection{2.4 Circuits}\label{circuits}}

Table 1 lists the circuits. The two amplitude-encoded ones share two elements: two-qubit convolutions on neighbouring pairs of qubits, and a pooling step in which one qubit of a pair controls a rotation of the other (Cong et al., 2019; Hur et al., 2022).

\textbf{Arm I head.} The gates follow the archived notebook. The 2,048 trunk features are normalised, written as the amplitudes of 11 qubits and passed through three stages. Every pair (a, b) of a stage passes through the interaction \(\exp(-i\theta(XX+YY)/2)\,\exp(-i\varphi ZZ/2)\), with the angles \(\theta\) and \(\varphi\) shared by all pairs of the stage, and then through a controlled X rotation and a controlled Z rotation from a to b with two further shared angles; qubit b stays active. The stages act on 5, 3 and 1 pairs, which gives 45 two-qubit gates and 12 angles. In the trials all 11 qubits are read out and feed the output layers of Section 2.1; in the notebook only the two qubits that stay active are.

\textbf{Arm R network.} The 784 pixels are padded to 1,024 values, normalised and written as the amplitudes of 10 qubits. Three stages act on 10, 5 and 3 active qubits. In each stage one convolution runs over all neighbouring pairs, first over the separate pairs (5, 2 and 1) and then over those in between (4, 2 and 1). It consists of XX, YY and ZZ rotations followed by a general rotation of each qubit (9 angles, shared by all pairs of the stage; in the first stage two further general rotations precede the first sweep, 15 angles). Pooling, on the separate pairs, is a general rotation of one qubit controlled by the other (3 angles). A general two-qubit unitary (15 angles) closes the circuit, and the probability of measuring 1 on one qubit is the class score.

\textbf{Arm M head.} No program or configuration of these trials survives, so the circuit is described from the notes of a pilot trial. Data re-uploading (Pérez-Salinas et al., 2020) alternates the input with trainable gates. In the notes, each of three layers writes the eight latent values as RY rotation angles on eight qubits, applies trainable rotations to every qubit and joins the qubits in a ring of controlled NOT gates; the expectation values of Pauli Z on the eight qubits feed one linear layer. The classical head has the same size: a hidden layer of eight units and one linear layer (72 and 9 parameters). This layout has 72 angles and 9 readout parameters, in agreement with the approximately 81 recorded for the sweep. The number of layers and the gates could not be checked against a program.

\needspace{24\baselineskip}

\textbf{Table 1.} Circuits of the three arms and of the resolution analysis. Two-qubit gates are counted before transpilation; the general two-qubit unitary of Arm R counts as one. Sources for the head-swap arms: the stored checkpoints of trial 2 (Arm I: qubits, stages, readout, parameters), an archived notebook of the same series (Arm I: gates, angles) and the notes of a pilot trial (Arm M).

{\footnotesize\setstretch{1.0}\setlength{\tabcolsep}{3.5pt}\begin{longtable}[]{@{}
  >{\raggedright\arraybackslash\hspace{0pt}}p{(\columnwidth - 8\tabcolsep) * \real{0.1555}}
  >{\raggedright\arraybackslash\hspace{0pt}}p{(\columnwidth - 8\tabcolsep) * \real{0.2304}}
  >{\raggedright\arraybackslash\hspace{0pt}}p{(\columnwidth - 8\tabcolsep) * \real{0.2148}}
  >{\raggedright\arraybackslash\hspace{0pt}}p{(\columnwidth - 8\tabcolsep) * \real{0.2304}}
  >{\raggedright\arraybackslash\hspace{0pt}}p{(\columnwidth - 8\tabcolsep) * \real{0.1689}}@{}}
\toprule\noalign{}
\begin{minipage}[b]{\linewidth}\raggedright\hspace{0pt}
\end{minipage} & \begin{minipage}[b]{\linewidth}\raggedright\hspace{0pt}
Arm I head
\end{minipage} & \begin{minipage}[b]{\linewidth}\raggedright\hspace{0pt}
Arm M head
\end{minipage} & \begin{minipage}[b]{\linewidth}\raggedright\hspace{0pt}
Arm R network
\end{minipage} & \begin{minipage}[b]{\linewidth}\raggedright\hspace{0pt}
Resolution analysis
\end{minipage} \\*
\midrule\noalign{}
\endhead
\bottomrule\noalign{}
\endlastfoot
Input & 2,048 trunk features & 8-dimensional latent & 784 pixels, padded to 1,024 & 4 to 1,024 pixels \\*
Encoding & amplitude & rotation angles, re-uploaded & amplitude & amplitude \\*
Qubits & 11 & 8 & 10 & 2 to 10 \\*
Layers & three convolution--pooling stages, 11 → 6 → 3 → 2 qubits & three re-uploading layers & three convolution--pooling stages, 10 → 5 → 3 → 2 qubits, and a dense block & state preparation only \\*
Entangling gates & 45: XX, YY, ZZ, controlled X and Z rotations & 24: controlled NOT in a ring, 8 per layer & 54: XX, YY, ZZ, controlled general rotations, dense block & set by the compiler \\*
Readout & all 11 qubits, then classical layers & Pauli Z on eight qubits, then a classical layer & probability of 1 on one qubit & none \\*
Trainable parameters & 14,551: 12 angles, 14,539 in the classical output layers & about 81: 72 angles, 9 in the readout & 57 angles & none \\*
\end{longtable}}

\hypertarget{statistical-analysis}{%
\subsection{2.5 Statistical analysis}\label{statistical-analysis}}

\begin{itemize}
\tightlist
\item
  \textbf{Arm I.} Per-cell differences and win counts at two aggregation levels; with two seeds no hypothesis test is reported. For trial 2 an interval for the choice of the test patients was added after the results were known: a bootstrap over the 215 test patients (10,000 draws, percentile interval) of the mean difference over its 12 pairs, for kappa and macro-F1 on the pooled rows.
\item
  \textbf{Arm M.} Paired per-seed differences on four metrics, with 95\% confidence intervals and p-values; the archived values are consistent with t intervals and two-sided paired t-tests over the 20 seeds. At four comparisons the Bonferroni threshold is 0.0125, which the Brier difference (p = 0.006) meets.
\item
  \textbf{Arm R.} Paired differences against the quantum network at each N, with 95\% confidence intervals from the t distribution and p-values from two-sided paired t-tests over the 20 repetitions. Across the 20 comparisons of the design the Bonferroni threshold is \(2.5\times10^{-3}\) (Results).
\end{itemize}

No minimum detectable effect was fixed in advance for any arm, so parity results are reported as no difference detected (Altman and Bland, 1995; Schuirmann, 1987).

Values are given at the precision of the released result files. The intervals and p-values of Arms M and R condition on their test sets and treat the 20 seeds or repetitions as independent (Bouthillier et al., 2021; Varoquaux, 2018).

\hypertarget{confound-gates}{%
\subsection{2.6 Confound gates}\label{confound-gates}}

Confound gates test whether simple covariates predict the label before any image model is trained. They were run for Arm I after the trials, on the official CBIS-DDSM training rows of both lesion types (2,838 rows from 1,243 patients), scored by macro-AUROC over the five BI-RADS classes with five-fold cross-validation grouped by patient (Supplementary Table 4). These rows are not the training set of the trials, which have their own split by patient; about nine in ten test rows of the trials are among them. Lesion-box geometry (width, height and aspect) reached 0.6475 (SD 0.0181) and the metadata fields 0.8710 (SD 0.0161), above the thresholds of the protocol (0.60 for geometry and single covariates, about 0.50 for metadata); the batch or site gate of the protocol was not run. A class-balanced logistic regression, a linear learner whose values are lower bounds, separated three acquisition fields (density, side and view), which reach 0.5705 (SD 0.0297; the threshold of 0.60 for these fields alone was set afterwards), from six radiologist lesion descriptors from which the BI-RADS category is assigned, which reach 0.8683. The descriptors are not inputs to any Arm I model, which sees image crops only. The gates use the lesion box of each row, which can differ from the box of the crop that the row shows (Section 2.1). Lesion-box geometry partly survives in the crops as image scale, because each crop is the box padded by 25\% and resized to 224 × 224 pixels, and box size mixes lesion extent with digitiser pixel pitch; it is therefore reported as a floor per task: 0.6956 for calcification, 0.6284 for mass and 0.6475 for pooled. Box height alone reaches slightly more (0.7000, 0.6358 and 0.6687). Because the floors are cross-validated on the official training rows and the arm values are measured on the test sets of the trials, comparisons with them are indicative (Supplementary Table 5). Gates were not run for Arms M and R; the clinical-only ablation of Arm M measures signal rather than serving as a gate.

\hypertarget{study-type-and-reporting}{%
\subsection{2.7 Study type and reporting}\label{study-type-and-reporting}}

All analyses are retrospective, on public datasets and on image dimensions from a proprietary corpus; no patients or members of the public were involved, and no external test set was used. The study was not registered in a public registry; the Arm I protocol was fixed in a dated internal document before the trials (Results). The statistics of Arm R and the depth-law fit were recomputed for this article from the released result files, and the runs with the published layout of its quantum network were made for it, whereas the Arm I values come from archived run outputs and the Arm M values from the summary tables of the 20-seed sweep. For trial 2 of Arm I, kappa, macro-F1 and accuracy were recomputed from the stored predictions and agree with the archived values. The confound gates were defined after the Arm I trials and run for Arm I only. BI-RADS labels carry reader variability (Berg et al., 2000), which no arm models, and the site field of RSNA-2023 is a potential shortcut input that was not ablated.

\hypertarget{simulation-status}{%
\subsection{2.8 Simulation status}\label{simulation-status}}

Every quantum number in this paper is an \textbf{exact classical statevector simulation}: the PennyLane (Bergholm et al., 2022) default.qubit device for Arms I and M and for the first layout of Arm R, there with backpropagation through the simulator, and for the published layout of Arm R a state-vector program written for this article, which agrees with PennyLane to within \(10^{-14}\). No quantum hardware was used. The one backend named, FakeKyiv, is a transpilation target used to count gates, not to execute circuits, and no device calibration figures are quoted because no device was used.

Software versions recorded for the environment of the analyses: Qiskit 2.5.2 with qiskit-ibm-runtime 0.49.0 (FakeKyiv), PennyLane 0.45.1, PyTorch 2.10.0 and torchvision 0.25.0. The GPU machine of Arm I had PyTorch 2.6.0, torchvision 0.21.0 and PennyLane 0.45.1 when its environment was recorded in November 2026; the versions at the time of the trials were not recorded, nor was that of the medmnist package.

\hypertarget{use-of-language-models}{%
\subsection{2.9 Use of language models}\label{use-of-language-models}}

Claude (Anthropic) was used under the authors' supervision to write and check scripts prepared for this article (Section 6), among them the state-vector program for the published layout of Arm R and the checks of the Arm I records, to write the program that checks the statements of Section 3.6, to search bibliographic databases and screen candidate works, to check reference records and identifiers against their registries, and to check the text against reporting guidelines. The authors reviewed the output and checked the references. The use of the tool in writing is declared at the end of the article.

\hypertarget{results}{%
\section{3. Results}\label{results}}

\hypertarget{study-design}{%
\subsection{3.1 Study design}\label{study-design}}

Four components were studied: three matched, paired comparisons and one resource measurement (Section 2). \textbf{Arm I} is an imaging head-swap on ordinal BI-RADS assessment, \textbf{Arm M} a multimodal fusion head-swap, and \textbf{Arm R} a matched-budget replication together with the resolution measurement. Arm I followed a protocol specified in a dated internal document before its trials, Arm M's protocol was fixed after two single-seed pilot trials and before the 20-seed sweep, and Arm R and the resolution analysis are exploratory; Supplementary Table 1 lists the departures from these protocols; all supplementary items are in the supplementary material. Every quantum number is an exact classical statevector simulation, and no quantum hardware was used.

The results are presented in that order: the resolution analysis first, because it explains the pattern of the three comparisons, then the comparisons.

\hypertarget{the-resolution-analysis}{%
\subsection{3.2 The resolution analysis}\label{the-resolution-analysis}}

Transpiling amplitude-encoding circuits to a superconducting backend model at five image sizes gives the measurements in Table 2.

\needspace{12\baselineskip}

\textbf{Table 2.} Measured transpilation of amplitude-encoding circuits, IBM FakeKyiv backend model in Qiskit (Javadi-Abhari et al., 2024), optimisation level 1, transpiler seed 7. Depth and gate count are post-transpilation totals; the two-qubit subset is not broken out in the released file.

{\footnotesize\setstretch{1.0}\setlength{\tabcolsep}{3.5pt}\begin{longtable}[]{@{}
  >{\raggedright\arraybackslash\hspace{0pt}}p{(\columnwidth - 8\tabcolsep) * \real{0.1454}}
  >{\raggedright\arraybackslash\hspace{0pt}}p{(\columnwidth - 8\tabcolsep) * \real{0.1678}}
  >{\raggedright\arraybackslash\hspace{0pt}}p{(\columnwidth - 8\tabcolsep) * \real{0.1678}}
  >{\raggedright\arraybackslash\hspace{0pt}}p{(\columnwidth - 8\tabcolsep) * \real{0.2595}}
  >{\raggedright\arraybackslash\hspace{0pt}}p{(\columnwidth - 8\tabcolsep) * \real{0.2595}}@{}}
\toprule\noalign{}
\begin{minipage}[b]{\linewidth}\raggedright\hspace{0pt}
Image
\end{minipage} & \begin{minipage}[b]{\linewidth}\raggedright\hspace{0pt}
Pixels
\end{minipage} & \begin{minipage}[b]{\linewidth}\raggedright\hspace{0pt}
Qubits
\end{minipage} & \begin{minipage}[b]{\linewidth}\raggedright\hspace{0pt}
Transpiled depth
\end{minipage} & \begin{minipage}[b]{\linewidth}\raggedright\hspace{0pt}
Transpiled gates
\end{minipage} \\*
\midrule\noalign{}
\endhead
\bottomrule\noalign{}
\endlastfoot
2×2 & 4 & 2 & 10 & 16 \\*
4×4 & 16 & 4 & 75 & 118 \\*
8×8 & 64 & 6 & 502 & 849 \\*
16×16 & 256 & 8 & 1,615 & 2,927 \\*
32×32 & 1,024 & 10 & 8,617 & 14,648 \\*
\end{longtable}}

A least-squares fit through the origin gives \textbf{depth ≈ 8.2886 × (pixel count)} (8.4664 with an intercept of -145.85) (Plesch and Brukner, 2011; Shende et al., 2006). At 512×512 the law predicts a transpiled depth of \(2.17\times10^{6}\), within 14\% of the \(1.9\times10^{6}\) that Anthony et al.~(2026a) report for their full amplitude-encoded quantum convolutional network at that size (their Fig. 12). The law is fitted on the five measured transpilations alone; because the reported value also contains the network's convolution and pooling layers, the agreement is a cross-check of order of magnitude rather than a validation. Depth per pixel ranges from 2.5 at 2×2 to 8.4 at 32×32 across the five sizes, and the fitted law follows the larger ones; applied to clinical resolutions, it is an extrapolation for this encoder. Table 3 applies the law to clinically relevant resolutions.

\needspace{20\baselineskip}

\textbf{Table 3.} Required transpiled depth at clinically relevant resolutions under the fitted law (depth = 8.2886 × pixel count), against an assumed near-term executable ceiling of \(10^{4}\) on total transpiled depth (published hardware executions report two-qubit gate counts and layers, so the comparison is indicative). Amplitude encoding pads the image vector to the next power of two (the qubit column), so for the four targets whose pixel count is not a power of two the encoded state is 1.23--1.60 times larger than the pixel count, and the depths shown are conservative; the padded BreastMNIST image is the 32×32 case of Table 2, with a measured depth of 8,617.

{\footnotesize\setstretch{1.0}\setlength{\tabcolsep}{3.5pt}\begin{longtable}[]{@{}
  >{\raggedright\arraybackslash\hspace{0pt}}p{(\columnwidth - 8\tabcolsep) * \real{0.5106}}
  >{\raggedright\arraybackslash\hspace{0pt}}p{(\columnwidth - 8\tabcolsep) * \real{0.1251}}
  >{\raggedright\arraybackslash\hspace{0pt}}p{(\columnwidth - 8\tabcolsep) * \real{0.0894}}
  >{\raggedright\arraybackslash\hspace{0pt}}p{(\columnwidth - 8\tabcolsep) * \real{0.1374}}
  >{\raggedright\arraybackslash\hspace{0pt}}p{(\columnwidth - 8\tabcolsep) * \real{0.1374}}@{}}
\toprule\noalign{}
\begin{minipage}[b]{\linewidth}\raggedright\hspace{0pt}
Target
\end{minipage} & \begin{minipage}[b]{\linewidth}\raggedright\hspace{0pt}
Pixels
\end{minipage} & \begin{minipage}[b]{\linewidth}\raggedright\hspace{0pt}
Qubits
\end{minipage} & \begin{minipage}[b]{\linewidth}\raggedright\hspace{0pt}
Transpiled depth
\end{minipage} & \begin{minipage}[b]{\linewidth}\raggedright\hspace{0pt}
× beyond executable \(10^{4}\)
\end{minipage} \\*
\midrule\noalign{}
\endhead
\bottomrule\noalign{}
\endlastfoot
BreastMNIST 28×28, the clinical benchmark of Anthony et al.~(2026a) & 784 & 10 & 6,498 & 0.65 \\*
371 × 442 downsample, the input-integrity condition & 163,982 & 18 & 1,359,179 & 135.92 \\*
Largest resolution tested by Anthony et al.~(2026a), 512×512 & 262,144 & 18 & 2,172,803 & 217.28 \\*
Proprietary DICOM corpus, median & 740,868 & 20 & 6,140,747 & 614.07 \\*
Hospital full-field digital mammogram, median & 6,822,900 & 23 & 56,552,183 & 5,655.22 \\*
\end{longtable}}

Inverting the law gives the other direction of the same statement: a depth of \(10^{4}\), an assumed ceiling for near-term execution, corresponds to about \textbf{1,206 pixels} (Haghshenas et al., 2026; Kim et al., 2023; Robledo-Moreno et al., 2025). Because the state is padded to a power of two, the largest state below that depth has 1,024 amplitudes, a 32×32 image.

\textbf{Lesion detectability sets the second requirement.} A separate, unpublished input-integrity measurement assessed what downsampling does to a mammogram (Section 2). For simulated microcalcifications of 200--500 µm inserted into a 12-bit acquisition, the detectability index \(d'\) was 2.70--2.87 at native resolution, essentially unchanged by windowed 8-bit conversion, and −0.03 to 0.30 at 371 × 442 pixels (Barrett et al., 1993; He and Park, 2013); the share of these lesions, seeded near a detection threshold of \(d'\) ≥ 4 (a Rose-type criterion; Burgess, 1999), that cleared it fell from 32\% to 0\%. At an intermediate 860 × 1,024 pixels \(d'\) was 0.16 to 1.47, and 2\% cleared the threshold. An earlier study found that removing the least significant bit of digitised mammograms reduced computer-aided detection of microcalcifications (Chan et al., 1994), so the 8-bit result applies to windowed conversion only. The signal of these lesions is therefore lost at 163,982 pixels, a resolution at which amplitude encoding needs 136 times the executable depth.

\textbf{The two requirements do not meet for amplitude encoding.} No resolution allows an amplitude-encoded quantum convolutional network both to run within a near-term depth budget and to preserve lesion detectability. This is a resource calculation on measured image dimensions, following the methodology of Anthony et al.~(2026a); it identifies where encoding research must deliver for quantum models to reach mammography.

\textbf{Angle encoding trades depth for width.} It is shallow but needs one qubit per pixel: 262,144 qubits at 512×512, and 6.8 million for a hospital mammogram (Anthony et al., 2026a; LaRose and Coyle, 2020).

Fig. 1 shows the measured transpilations with the fitted law and the cross-check against Anthony et al.~(2026a) in panel (a), and the required depth at each clinical resolution relative to the executable ceiling in panel (b).

\begin{figure}[htb]
\centering
\includegraphics[width=\linewidth,height=0.58\textheight,keepaspectratio]{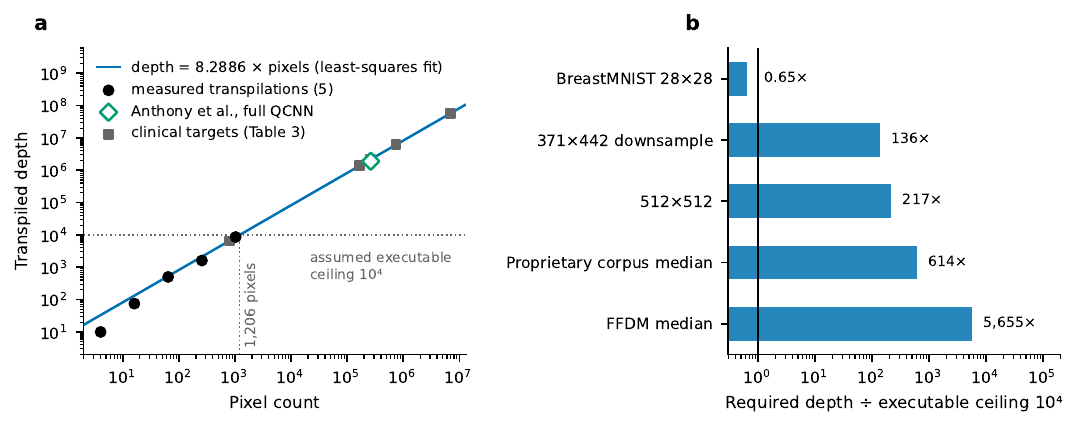}
\caption*{\textbf{Figure 1.} Encoding depth against image resolution. (a) Transpiled depth of amplitude-encoding circuits (IBM FakeKyiv backend model, optimisation level 1, transpiler seed 7) at five image sizes (black circles), with the least-squares law through the origin (8.2886 × pixel count, solid line). The open diamond is the transpiled depth that Anthony et al.~(2026a) report for their full amplitude-encoded network at 512 × 512 (\(1.9\times10^{6}\); their Fig. 12), and grey squares mark the clinical targets of Table 3. Dotted lines mark the assumed executable ceiling of \(10^{4}\) and the corresponding pixel budget (1,206 pixels). (b) Required depth at each clinical resolution divided by the ceiling. Lesion detectability at the 371 × 442 condition (\(d'\) −0.03 to 0.30, against 2.70--2.87 at native resolution) is taken from a separate, unpublished input-integrity measurement.}
\end{figure}

\hypertarget{arm-i-bi-rads-head-swap-at-two-seeds}{%
\subsection{3.3 Arm I: BI-RADS head-swap at two seeds}\label{arm-i-bi-rads-head-swap-at-two-seeds}}

Arm I compares a hybrid quantum head with a classical head, both behind a ResNet50 trunk, on ordinal BI-RADS assessment at two seeds (42 and 43). It is reported descriptively from the archived run outputs; the trainings themselves cannot be repeated with the released code (Section 4.6). Its counts are rows, and rows can share an image crop (Section 2.1).

\needspace{15\baselineskip}

\textbf{Table 4.} Quantum minus classical, seed-averaged aggregation: 36 paired cells (task × training fraction × trial). The generalisation gap is given for trial 1 (18 cells), whose training score covers the rows used for training.

{\footnotesize\setstretch{1.0}\setlength{\tabcolsep}{3.5pt}\begin{longtable}[]{@{}
  >{\raggedright\arraybackslash\hspace{0pt}}p{(\columnwidth - 10\tabcolsep) * \real{0.3666}}
  >{\raggedright\arraybackslash\hspace{0pt}}p{(\columnwidth - 10\tabcolsep) * \real{0.0783}}
  >{\raggedright\arraybackslash\hspace{0pt}}p{(\columnwidth - 10\tabcolsep) * \real{0.1033}}
  >{\raggedright\arraybackslash\hspace{0pt}}p{(\columnwidth - 10\tabcolsep) * \real{0.1033}}
  >{\raggedright\arraybackslash\hspace{0pt}}p{(\columnwidth - 10\tabcolsep) * \real{0.1964}}
  >{\raggedright\arraybackslash\hspace{0pt}}p{(\columnwidth - 10\tabcolsep) * \real{0.1521}}@{}}
\toprule\noalign{}
\begin{minipage}[b]{\linewidth}\raggedright\hspace{0pt}
Metric
\end{minipage} & \begin{minipage}[b]{\linewidth}\raggedright\hspace{0pt}
n cells
\end{minipage} & \begin{minipage}[b]{\linewidth}\raggedright\hspace{0pt}
Mean (Q − C)
\end{minipage} & \begin{minipage}[b]{\linewidth}\raggedright\hspace{0pt}
Median
\end{minipage} & \begin{minipage}[b]{\linewidth}\raggedright\hspace{0pt}
Quantum wins
\end{minipage} & \begin{minipage}[b]{\linewidth}\raggedright\hspace{0pt}
Reading
\end{minipage} \\*
\midrule\noalign{}
\endhead
\bottomrule\noalign{}
\endlastfoot
QWK (ordinal primary) & 36 & \textbf{+0.0151} & +0.0025 & 18 / 36 & close \\*
macro-F1 & 36 & \textbf{−0.0129} & −0.0090 & 13 / 36 & classical ahead \\*
macro-AUROC (discrimination) & 36 & \textbf{−0.0160} & −0.0167 & 6 / 36 & classical ahead \\*
Generalisation gap, macro-F1 (train − test), trial 1 & 18 & \textbf{+0.0203} & +0.0227 & larger for quantum in 11 / 18 & no smaller gap \\*
Generalisation gap, QWK (train − test), trial 1 & 18 & \textbf{+0.0244} & +0.0366 & larger for quantum in 12 / 18 & no smaller gap \\*
\end{longtable}}

\needspace{8\baselineskip}

\textbf{Table 5.} The same measurements, per-seed aggregation: 72 paired cells (task × training fraction × seed × trial).

{\footnotesize\setstretch{1.0}\setlength{\tabcolsep}{3.5pt}\begin{longtable}[]{@{}
  >{\raggedright\arraybackslash\hspace{0pt}}p{(\columnwidth - 8\tabcolsep) * \real{0.2771}}
  >{\raggedright\arraybackslash\hspace{0pt}}p{(\columnwidth - 8\tabcolsep) * \real{0.1464}}
  >{\raggedright\arraybackslash\hspace{0pt}}p{(\columnwidth - 8\tabcolsep) * \real{0.1922}}
  >{\raggedright\arraybackslash\hspace{0pt}}p{(\columnwidth - 8\tabcolsep) * \real{0.1922}}
  >{\raggedright\arraybackslash\hspace{0pt}}p{(\columnwidth - 8\tabcolsep) * \real{0.1922}}@{}}
\toprule\noalign{}
\begin{minipage}[b]{\linewidth}\raggedright\hspace{0pt}
Metric
\end{minipage} & \begin{minipage}[b]{\linewidth}\raggedright\hspace{0pt}
n cells
\end{minipage} & \begin{minipage}[b]{\linewidth}\raggedright\hspace{0pt}
Mean (Q − C)
\end{minipage} & \begin{minipage}[b]{\linewidth}\raggedright\hspace{0pt}
Median
\end{minipage} & \begin{minipage}[b]{\linewidth}\raggedright\hspace{0pt}
Quantum wins
\end{minipage} \\*
\midrule\noalign{}
\endhead
\bottomrule\noalign{}
\endlastfoot
QWK & 72 & \textbf{+0.0151} & +0.0209 & 43 / 72 \\*
macro-F1 & 72 & \textbf{−0.0129} & −0.0064 & 29 / 72 \\*
macro-AUROC & 72 & \textbf{−0.0160} & −0.0142 & 18 / 72 \\*
\end{longtable}}

Tables 4 and 5 give the same 144 arm-cells at two aggregation levels, seed-averaged (36 cells) and per seed (72 cells): the mean differences are identical, and the win counts follow the aggregation. On ordinal agreement the two heads are close (quadratic weighted kappa +0.0151; quantum ahead in 18 of 36 cells), and on discrimination the classical head is ahead (macro-AUROC −0.0160; quantum ahead in 6 of 36 cells) (Cohen, 1968). The mean differences have the same sign in both trials: +0.0156, −0.0120 and −0.0226 for quadratic weighted kappa, macro-F1 and macro-AUROC in trial 1, and +0.0146, −0.0138 and −0.0094 in trial 2. Counted once per run, by the pooled score, the means over 24 pairs are +0.0182, −0.0116 and −0.0154. At the two smallest training fractions the quantum head is ahead in three of four comparisons on quadratic weighted kappa (−0.0299 to +0.0759), level or behind on macro-F1 (−0.0512 to +0.0014) and behind on macro-AUROC (−0.0417 to −0.0008).

\textbf{How firm the differences are.} Two checks on trial 2 show the size of the chance variation. A bootstrap over the 215 test patients gives a 95\% interval of −0.0246 to +0.0570 for the mean difference in kappa over its 12 pairs (+0.0180) and of −0.0326 to +0.0073 for macro-F1 (−0.0124), so with this test set neither difference can be told from zero. One further pair of runs at 100\%, trained with the same configuration just before trial 2 and not part of the tables, shows the variation between trainings. Its quantum run equals the run of trial 2 with seed 42 in every test prediction. Its classical run differs from the tabulated one in 142 of 462 predictions and scores higher (pooled kappa 0.4703 against 0.3918, macro-F1 0.5171 against 0.5116, macro-AUROC 0.8112 against 0.7946). With it in place of the tabulated run, the mean differences over the 36 cells would be +0.0114 for kappa and −0.0131 for macro-F1.

\textbf{Generalisation gap.} In trial 1 the mean macro-F1 gap is 0.3572 for the classical head and 0.3774 for the quantum head. It is larger for the quantum head in 11 of 18 cells, and the order changes with the fraction (+0.0293 at 10\%, −0.0461 at 20\%); the smaller gap that the protocol expected in the low-data regime does not appear consistently (Caro et al., 2022; Gil-Fuster et al., 2024). The train--test differences of trial 2 cannot be compared with these values. Below 100\% its training score includes rows that were not used for training, nine in ten at the 10\% fraction. At 100\% both trials score the same training rows, and the gap of trial 2 is smaller for both heads (classical 0.2368 against 0.3745, quantum 0.3304 against 0.4106).

\textbf{Headroom.} Test macro-AUROC across the 144 arm-cells spans 0.6273 to 0.8561, and the best value on the hardest task, mass, is 0.7491. The best quadratic weighted kappa reached on mass is 0.3621 and on calcification 0.6505 (Brenner and Kliebsch, 1996). On these test sets BI-RADS 0, 2, 3, 4 and 5 number 20, 20, 45, 104 and 44 rows for mass and 12, 74, 15, 105 and 23 for calcification (pooled 32, 94, 60, 209 and 67). Confound gates (Section 2) give a lesion-box geometry floor for each task, the macro-AUROC reached from the width, height and aspect of the annotated lesion box: 0.6956 for calcification, 0.6284 for mass and 0.6475 for pooled. Averaged over the 24 cells of its task, every arm exceeds its floor, by 0.0550 to 0.1105, and 4 of the 144 cells do not (Supplementary Table 5); against box height alone, which reaches slightly more (Section 2.6), it is 8 cells; because the floors are cross-validated on the official training rows and the arm values come from the test sets of the trials, the comparison is indicative. With both arms close to the floor on the hardest task, an inductive-bias difference has limited room to appear.

\textbf{Second trial.} Trial 2, with a decoder chosen on the validation rows for each run, did not raise the test scores. Its mean quadratic weighted kappa is 0.2899 against 0.3401 in trial 1 for the classical head and 0.3045 against 0.3556 for the quantum head, and its mean macro-F1 is 0.3655 against 0.4027 and 0.3516 against 0.3907. The smaller gap at 100\% therefore comes from lower training scores (macro-F1 0.6714 against 0.8183 and 0.7094 against 0.8491).

Fig. 2 shows test quadratic weighted kappa and test macro-AUROC against training fraction for both arms, both trials and both seeds, with the geometry floor of each task.

\begin{figure}[htb]
\centering
\includegraphics[width=\linewidth,height=0.58\textheight,keepaspectratio]{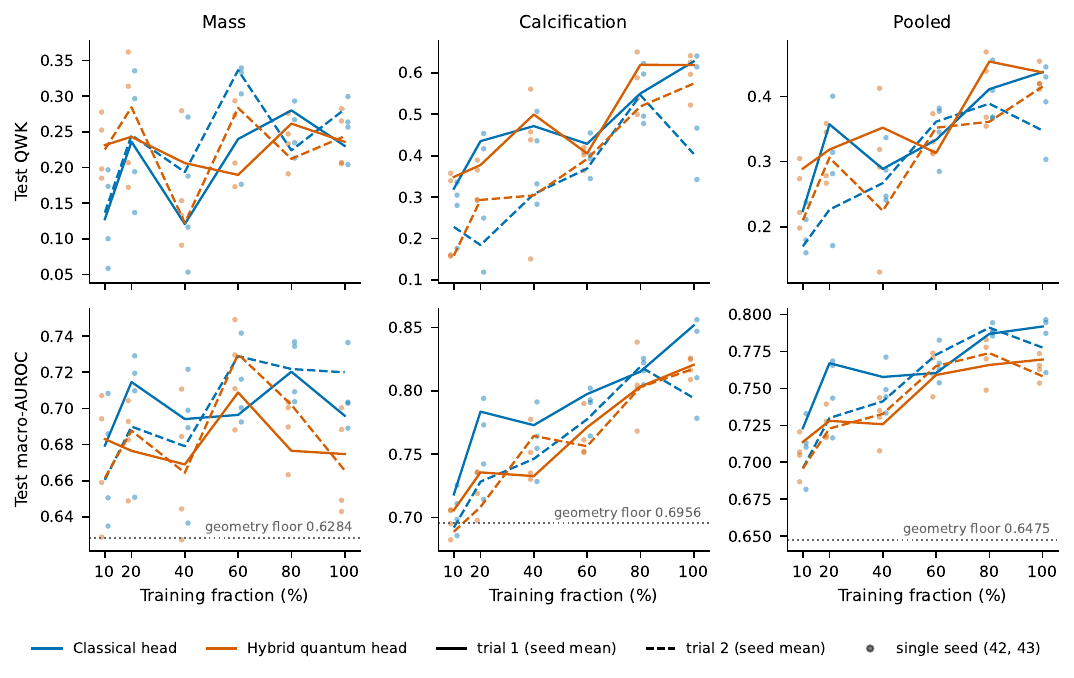}
\caption*{\textbf{Figure 2.} Arm I, the two-seed BI-RADS head-swap. Test quadratic weighted kappa (top) and test macro-AUROC (bottom) against training fraction for the classical head (blue) and the hybrid quantum head (orange), for the mass, calcification and pooled tasks (three scorings of the same runs). Lines are seed means for trial 1 (solid) and trial 2 (dashed); points are single seeds (42 and 43), offset horizontally for legibility. Dotted lines give the lesion-box geometry floor of each task, cross-validated on the official training rows, so the comparison with test values is indicative.}
\end{figure}

\needspace{13\baselineskip}

\hypertarget{arm-m-multimodal-fusion-head-at-twenty-seeds}{%
\subsection{3.4 Arm M: multimodal fusion head at twenty seeds}\label{arm-m-multimodal-fusion-head-at-twenty-seeds}}

\textbf{Table 6.} Paired per-seed differences, 20 paired seeds (42--61), classical multilayer-perceptron head against the data-reuploading variational head on the same stored features.

{\footnotesize\setstretch{1.0}\setlength{\tabcolsep}{3.5pt}\begin{longtable}[]{@{}
  >{\raggedright\arraybackslash\hspace{0pt}}p{(\columnwidth - 10\tabcolsep) * \real{0.3144}}
  >{\raggedright\arraybackslash\hspace{0pt}}p{(\columnwidth - 10\tabcolsep) * \real{0.1271}}
  >{\raggedright\arraybackslash\hspace{0pt}}p{(\columnwidth - 10\tabcolsep) * \real{0.1033}}
  >{\raggedright\arraybackslash\hspace{0pt}}p{(\columnwidth - 10\tabcolsep) * \real{0.2736}}
  >{\raggedright\arraybackslash\hspace{0pt}}p{(\columnwidth - 10\tabcolsep) * \real{0.0783}}
  >{\raggedright\arraybackslash\hspace{0pt}}p{(\columnwidth - 10\tabcolsep) * \real{0.1033}}@{}}
\toprule\noalign{}
\begin{minipage}[b]{\linewidth}\raggedright\hspace{0pt}
Metric
\end{minipage} & \begin{minipage}[b]{\linewidth}\raggedright\hspace{0pt}
Classical
\end{minipage} & \begin{minipage}[b]{\linewidth}\raggedright\hspace{0pt}
Quantum
\end{minipage} & \begin{minipage}[b]{\linewidth}\raggedright\hspace{0pt}
Paired \(\Delta\) (Q − C), 95\% CI
\end{minipage} & \begin{minipage}[b]{\linewidth}\raggedright\hspace{0pt}
p
\end{minipage} & \begin{minipage}[b]{\linewidth}\raggedright\hspace{0pt}
Quantum wins
\end{minipage} \\*
\midrule\noalign{}
\endhead
\bottomrule\noalign{}
\endlastfoot
AUROC & 0.6173 & 0.6110 & \textbf{−0.0063} {[}−0.0132, +0.0006{]} & 0.071 & 7 / 20 \\*
AUPRC & 0.0304 & 0.0318 & +0.0013 {[}−0.0012, +0.0038{]} & 0.280 & 11 / 20 \\*
Sensitivity at 90\% specificity & 0.2056 & 0.2598 & +0.0542 {[}−0.0089, +0.1174{]} & 0.088 & 12 / 20 \\*
Brier (lower is better) & 0.2439 & 0.2475 & \textbf{+0.0036} {[}+0.0011, +0.0061{]} & \textbf{0.006} & 3 / 20 \\*
\end{longtable}}

\textbf{Fusion heads at 20 paired seeds (Table 6).} No difference between the heads was detected on AUROC or AUPRC at 20 paired seeds (Altman and Bland, 1995), and of the four metrics of the table only the Brier score clears significance (p = 0.006, classical better in 17 of 20 seeds), in favour of the classical head.

\textbf{The largest-looking difference is not significant.} Sensitivity at 90\% specificity (+0.0542) has p = 0.088, its interval crosses zero, and the classical arm alone ranges from 0.085 to 0.346 across seeds; resolving it would need roughly 50 paired seeds. At the fixed threshold of 0.5 the quantum head has a higher recall (0.6830 against 0.6389), a lower precision (0.023 against 0.026) and a lower F1 (0.0446 against 0.0494): it predicts positive slightly more often. These three values are descriptive and were not tested.

\textbf{More seeds, rather than pairing, would tighten the intervals.} The per-seed AUROCs of the two arms are essentially uncorrelated (r = +0.01), so pairing does not reduce the variance of the test (p = 0.071 paired against 0.065 unpaired).

\textbf{Calibration.} At 2\% prevalence a constant base-rate predictor scores a Brier of 0.0196 and a constant 0.5 predictor 0.2500; the classical head scores 0.2439 and the quantum head 0.2475, both close to the constant-0.5 value. The Brier difference therefore reflects which arm's outputs sit closer to 0.5, and recalibration on the validation split (Platt or isotonic) is a natural next step.

\textbf{The clinical fields carry signal that the fusion does not yet extract (Akselrod-Ballin et al., 2019).} Fused (0.6164) is nominally below imaging-only (0.6194; Supplementary Table 2), while clinical-only reaches 0.5664 with a 95\% interval of {[}0.560, 0.573{]}, well above chance. Three improvements to the clinical encoding are identified. In RSNA screening the BI-RADS value 0 means an incomplete assessment that calls for additional imaging (D'Orsi et al., 2013; Wu et al., 2020), whereas the encoding used here placed it at the bottom of the ordinal scale; missing values were mapped to 0 on the same axis as real levels, and BI-RADS is missing for about half of RSNA; and the site field is a scanner/site identifier rather than a clinical variable, so part of the clinical-only signal may reflect site. A fused latent wider than 8 dimensions may also help.

\textbf{Reading Arm M.} Absolute performance on this benchmark varied between runs (classical AUROC 0.875 in a single-seed trial and 0.6173 in the 20-seed sweep; Supplementary Table 3). Three explanations are open, and the run that would separate them, one seed under both procedures on one split, was not made. The sweep probably worked on stored fused values, which leaves the clinical encoder and the fusion layer at their start values. The image trunk may have been trained in the single-seed trial and fixed in the sweep. And the split of the single-seed trial may have shared patients between its parts, an issue that the patient-level split of the sweep removed; the number of positive test cases, 153, is the same in both. No conclusion rests on the single-seed value. Arm M is read through the paired differences within the sweep, whose values are taken from the sweep's summary tables (Bouthillier et al., 2021). At AUROC around 0.61 and AUPRC around 0.03 the comparison is between two heads on a weak shared representation. The images of 224 pixels also lie below the sizes at which simulated microcalcifications remain detectable (Section 3.2).

\needspace{17\baselineskip}

\hypertarget{arm-r-matched-budget-replication}{%
\subsection{3.5 Arm R: matched-budget replication}\label{arm-r-matched-budget-replication}}

\textbf{Table 7.} Balanced accuracy on the fixed 84-image BreastMNIST test set, mean over 20 repetitions ± 95\% confidence-interval half-width (t distribution, 19 degrees of freedom), all arms on identical splits. PCA + LR has 57 parameters from N = 80, 20 at N = 20 and 40 at N = 40. The intervals reflect variation over the 20 training repetitions on this one test set (Bouthillier et al., 2021; Varoquaux, 2018). The first QCNN column gives the values reported by Anthony et al.~(2026a), whose logs are public (Anthony et al., 2026b); the second is our replication with the published layout, the third our first version (Section 2.3).

{\scriptsize\setstretch{1.0}\setlength{\tabcolsep}{2.6pt}\begin{longtable}[]{@{}
  >{\raggedright\arraybackslash\hspace{0pt}}p{(\columnwidth - 14\tabcolsep) * \real{0.0440}}
  >{\raggedright\arraybackslash\hspace{0pt}}p{(\columnwidth - 14\tabcolsep) * \real{0.0852}}
  >{\raggedright\arraybackslash\hspace{0pt}}p{(\columnwidth - 14\tabcolsep) * \real{0.1451}}
  >{\raggedright\arraybackslash\hspace{0pt}}p{(\columnwidth - 14\tabcolsep) * \real{0.1451}}
  >{\raggedright\arraybackslash\hspace{0pt}}p{(\columnwidth - 14\tabcolsep) * \real{0.1451}}
  >{\raggedright\arraybackslash\hspace{0pt}}p{(\columnwidth - 14\tabcolsep) * \real{0.1451}}
  >{\raggedright\arraybackslash\hspace{0pt}}p{(\columnwidth - 14\tabcolsep) * \real{0.1451}}
  >{\raggedright\arraybackslash\hspace{0pt}}p{(\columnwidth - 14\tabcolsep) * \real{0.1451}}@{}}
\toprule\noalign{}
\begin{minipage}[b]{\linewidth}\raggedright\hspace{0pt}
N
\end{minipage} & \begin{minipage}[b]{\linewidth}\raggedright\hspace{0pt}
QCNN, Anthony et al.~(2026a)
\end{minipage} & \begin{minipage}[b]{\linewidth}\raggedright\hspace{0pt}
QCNN 57p, published layout
\end{minipage} & \begin{minipage}[b]{\linewidth}\raggedright\hspace{0pt}
QCNN 57p, separate pairs
\end{minipage} & \begin{minipage}[b]{\linewidth}\raggedright\hspace{0pt}
Matched CNN 56p
\end{minipage} & \begin{minipage}[b]{\linewidth}\raggedright\hspace{0pt}
Avg-pool + LR, 50p
\end{minipage} & \begin{minipage}[b]{\linewidth}\raggedright\hspace{0pt}
PCA + LR, up to 57p
\end{minipage} & \begin{minipage}[b]{\linewidth}\raggedright\hspace{0pt}
Large CNN, 25,633p
\end{minipage} \\*
\midrule\noalign{}
\endhead
\bottomrule\noalign{}
\endlastfoot
20 & 0.586 & 0.597~±~0.028 & 0.596~±~0.031 & 0.560~±~0.025 & \textbf{0.630~±~0.026} & 0.648~±~0.026 & 0.642~±~0.034 \\*
40 & 0.604 & 0.625~±~0.006 & 0.627~±~0.006 & 0.560~±~0.023 & \textbf{0.678~±~0.015} & 0.671~±~0.025 & 0.673~±~0.030 \\*
80 & 0.603 & 0.617~±~0.008 & 0.625~±~0.007 & 0.590~±~0.011 & \textbf{0.690~±~0.014} & 0.711~±~0.019 & 0.710~±~0.018 \\*
160 & 0.620 & 0.633~±~0.009 & 0.627~±~0.007 & 0.585~±~0.014 & \textbf{0.715~±~0.015} & 0.715~±~0.017 & 0.728~±~0.018 \\*
294 & 0.619 & 0.628~±~0.006 & 0.629~±~0.005 & 0.583~±~0.011 & \textbf{0.726~±~0.008} & 0.723~±~0.013 & 0.762~±~0.011 \\*
\end{longtable}}

\textbf{The replication (Table 7).} The re-implemented quantum network tracks the reported curve (0.597 → 0.628 against 0.586 → 0.619) to within 2.1 accuracy points at all five training sizes, with the same plateau near 62--63\% (Anthony et al., 2026a). The layout of the convolution matters little: the version with separate pairs differs by −0.8 to +0.6 accuracy points (published minus separate), and of these five descriptive comparisons only N = 80 has p \textless{} 0.05 (p = 0.004), with the simpler layout ahead. The observation of Anthony et al.~(2026a) that an architecture-matched CNN (Hur et al., 2022) trails the quantum network also replicates: our re-implementation of that CNN (56 parameters; 57 in the original) trails by 2.7 to 6.5 accuracy points (p = 0.042 at N = 20, below 0.002 at the larger sizes). It reaches 0.560 to 0.590, whereas theirs stays at chance.

\needspace{13\baselineskip}

\textbf{Table 8.} Paired differences against the 57-parameter quantum network with the published layout, 20 repetitions, identical splits. Supplementary Table 7 gives the same comparisons for the first layout.

{\footnotesize\setstretch{1.0}\setlength{\tabcolsep}{3.5pt}\begin{longtable}[]{@{}
  >{\raggedright\arraybackslash\hspace{0pt}}p{(\columnwidth - 10\tabcolsep) * \real{0.0569}}
  >{\raggedright\arraybackslash\hspace{0pt}}p{(\columnwidth - 10\tabcolsep) * \real{0.1354}}
  >{\raggedright\arraybackslash\hspace{0pt}}p{(\columnwidth - 10\tabcolsep) * \real{0.2958}}
  >{\raggedright\arraybackslash\hspace{0pt}}p{(\columnwidth - 10\tabcolsep) * \real{0.1945}}
  >{\raggedright\arraybackslash\hspace{0pt}}p{(\columnwidth - 10\tabcolsep) * \real{0.1354}}
  >{\raggedright\arraybackslash\hspace{0pt}}p{(\columnwidth - 10\tabcolsep) * \real{0.1820}}@{}}
\toprule\noalign{}
\begin{minipage}[b]{\linewidth}\raggedright\hspace{0pt}
N
\end{minipage} & \begin{minipage}[b]{\linewidth}\raggedright\hspace{0pt}
Avg-pool + LR (50p) − QCNN
\end{minipage} & \begin{minipage}[b]{\linewidth}\raggedright\hspace{0pt}
95\% CI
\end{minipage} & \begin{minipage}[b]{\linewidth}\raggedright\hspace{0pt}
paired p
\end{minipage} & \begin{minipage}[b]{\linewidth}\raggedright\hspace{0pt}
Matched CNN (56p) − QCNN
\end{minipage} & \begin{minipage}[b]{\linewidth}\raggedright\hspace{0pt}
paired p
\end{minipage} \\*
\midrule\noalign{}
\endhead
\bottomrule\noalign{}
\endlastfoot
20 & \textbf{+0.033333} & {[}+0.011899, +0.054768{]} & \({4.167248\times10^{-3}}\) & −0.037500 & \({4.217336\times10^{-2}}\) \\*
40 & \textbf{+0.052976} & {[}+0.038461, +0.067491{]} & \({3.303941\times10^{-7}}\) & −0.065476 & \({1.683272\times10^{-5}}\) \\*
80 & \textbf{+0.073214} & {[}+0.057531, +0.088898{]} & \({7.637149\times10^{-9}}\) & −0.027381 & \({1.492098\times10^{-3}}\) \\*
160 & \textbf{+0.082143} & {[}+0.064166, +0.100120{]} & \({1.074366\times10^{-8}}\) & −0.048214 & \({2.005064\times10^{-5}}\) \\*
294 & \textbf{+0.098214} & {[}+0.087850, +0.108579{]} & \({3.707513\times10^{-14}}\) & −0.045238 & \({1.979037\times10^{-6}}\) \\*
\end{longtable}}

\textbf{Matched-budget controls (Table 8).} A 50-parameter classical model, with fewer trainable parameters than the quantum network and no learned feature extractor, is ahead at every training size, including N = 20 (+0.033333, p = \(4.167248\times10^{-3}\)); the PCA variant is ahead at every training size as well (+0.051190 at N = 20, p = \(1.609\times10^{-5}\)). Across the 20 comparisons of the design a Bonferroni threshold of \(2.5\times10^{-3}\) is met by the 50-parameter model at four of the five training sizes, all except N = 20.

\textbf{What this shows.} At this budget, parameter efficiency depends on the shape of the control: a 56-parameter convolutional architecture is a weak classical baseline, whereas a simple pooled linear model is a strong one (Bermejo et al., 2026; Varoquaux and Cheplygina, 2022). This sharpens the central observation of Anthony et al.~(2026a) that data encoding, rather than optimisation or generalisation, is the binding constraint (Pesah et al., 2021).

In our runs the unconstrained 25,633-parameter CNN reaches 0.642 at N = 20, above the quantum network's 0.597 (paired difference +0.045238, p = \(1.726010\times10^{-3}\)), whereas Anthony et al.~(2026a) report the quantum network ahead of its unconstrained CNN at N = 20 (58.6\% against about 55\%); training details not specified in the original study may account for the difference.

Fig. 3 shows all five arms with 95\% confidence bands (a) and the paired differences against the quantum network (b).

\begin{figure}[htb]
\centering
\includegraphics[width=\linewidth,height=0.58\textheight,keepaspectratio]{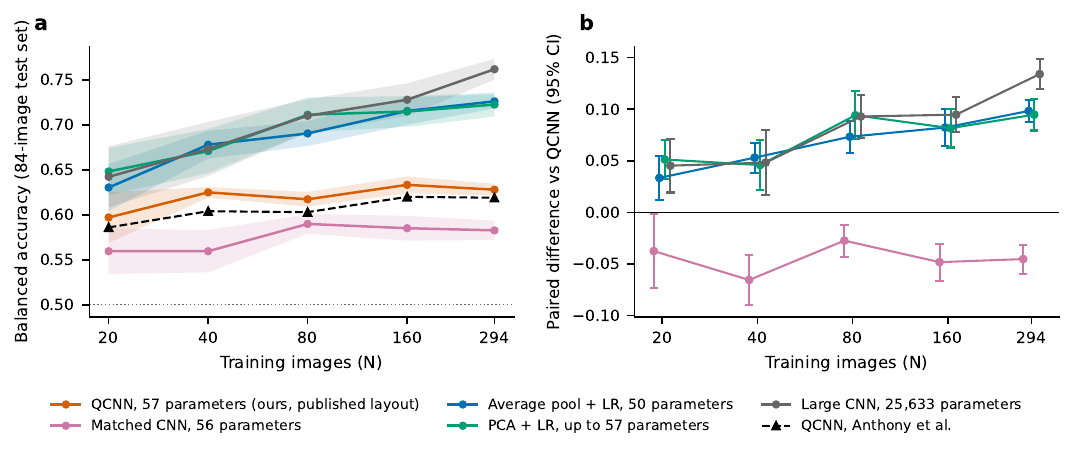}
\caption*{\textbf{Figure 3.} Arm R, matched-budget replication on BreastMNIST. (a) Balanced accuracy on the fixed 84-image test set against training-set size, mean over 20 repetitions with 95\% confidence bands (t distribution), for the re-implemented 57-parameter quantum convolutional network with the published layout, the 56-parameter matched CNN, the 50-parameter average-pool logistic regression, the PCA logistic regression with up to 57 parameters and the 25,633-parameter CNN; the dashed line gives the values reported by Anthony et al.~(2026a) for the quantum network. (b) Paired differences against the quantum network with 95\% confidence intervals; points are offset horizontally for legibility.}
\end{figure}

\hypertarget{what-the-circuits-can-represent}{%
\subsection{3.6 What the circuits can represent}\label{what-the-circuits-can-represent}}

The two amplitude-encoded circuits can be described exactly, without training.

\textbf{The encoding fixes the function class.} Let x be the normalised input, \(U(\theta)\) the circuit and O the measured observable. The encoded state has the entries of x as its amplitudes, so each readout is the quadratic form \(f(x)=x^{\mathsf T}H(\theta)\,x\) with \(H(\theta)=U(\theta)^{\dagger}\,O\,U(\theta)\). Every function of this kind lies in the feature space of the classical kernel \((x\cdot x')^2\), the fidelity kernel of the amplitude encoding (Havlíček et al., 2019), whatever the circuit that follows. The angles choose a member of this class: 12 angles set all 2,048 × 2,048 matrices of the Arm I head, and 57 set one 1,024 × 1,024 matrix in the Arm R network. The eigenvalues of H do not depend on the angles. They are +1 and −1 in equal number in Arm I, and 1 and 0 in equal number in Arm R, so training can turn the quadratic form but not rescale it.

\textbf{The entangling layout decides which features interact.} In the Arm I head the pairs of a stage are disjoint, so each readout depends on a fixed group of qubits. With the gates of the archived notebook, every readout of qubits 1 to 8 depends on these eight qubits only and every readout of qubits 9 to 11 on these three only, and no gate joins the two groups. In terms of the trunk features, the readouts of the first group contain products of features whose positions differ by a multiple of eight, and those of the second contain products within blocks of eight consecutive features; every other product is absent, whatever the angles. The order of the trunk features carries no meaning of its own, and the trunk can adapt to this grouping because its last two blocks are trained jointly with the head. In the Arm R network neighbouring pairs overlap and the dense block joins the last two qubits; the readout depends on all ten, and every pair of pixels can interact.

\textbf{Check.} We built the complete unitaries of the Arm I head and of both layouts of the Arm R network for random angles. The quadratic forms reproduce the circuits' readouts to within \(10^{-10}\), and the spectra and the groups of qubits are as stated, for the Arm I circuit with all 11 qubits read out as well as with the two of the notebook.

\textbf{Reading the comparisons.} The quantum heads of Arms I and R are thus strongly structured quadratic models. In Arm I such forms, with 12 angles in all, stand against a convolution network with 1,527 parameters in the same place, before the same output layers; in Arm R one form with 57 angles is set against a linear model on 49 pooled pixels. The small differences in Arm I and the lead of the pooled linear model in Arm R describe this function class on these data. They also show where a circuit gains room: an encoding that creates the products a task needs, such as re-uploading (Pérez-Salinas et al., 2020; Schuld et al., 2021), and an entangling layout that joins all qubits before the readout.

\hypertarget{the-four-components-together}{%
\subsection{3.7 The four components together}\label{the-four-components-together}}

\begin{enumerate}
\def\labelenumi{\arabic{enumi}.}
\tightlist
\item
  \textbf{Encoding depth against lesion detectability.} 136× beyond the assumed executable depth at the downsample where \(d'\) has fallen from 2.70--2.87 to −0.03 to 0.30, and 5,655× at full hospital resolution: amplitude encoding of mammographic pixels at these resolutions calls for more efficient encodings and deeper circuits.
\item
  \textbf{BI-RADS head-swap, two seeds, descriptive.} Level on ordinal agreement; macro-AUROC −0.0160 for the quantum head, and no smaller generalisation gap.
\item
  \textbf{Multimodal fusion head, 20 seeds.} ΔAUROC −0.0063 {[}−0.0132, +0.0006{]}: no difference detected, with clinical signal identified for future fusion designs.
\item
  \textbf{Matched-budget replication, 20 repetitions.} A 50-parameter classical control is ahead at every N, which shows that parameter-efficiency comparisons depend on the choice of control.
\end{enumerate}

\hypertarget{discussion}{%
\section{4. Discussion}\label{discussion}}

\hypertarget{a-common-mechanism-across-the-three-comparisons}{%
\subsection{4.1 A common mechanism across the three comparisons}\label{a-common-mechanism-across-the-three-comparisons}}

Read together, the three comparisons share one mechanism. In the BI-RADS head-swap the quantum component had 12 trainable angles, between a 23.5 M-parameter trunk and output layers with 14,539 parameters that both arms share in form. In the multimodal fusion head it had approximately 81 parameters after an approximately 11 M-parameter trunk, on an 8-dimensional latent. In both the trunk fixes what information reaches the head. A head of this size has limited leverage on the final metric in either direction, so parity at the head is the expected outcome whatever the merits of the quantum function class (Duong et al., 2026; Kölle et al., 2024). Section 3.6 states that class for the amplitude-encoded head: quadratic forms of the trunk features, shaped by 12 angles.

The resolution analysis explains why the quantum component sits at the end of a classical network: amplitude encoding of the image itself, at a resolution that preserves lesion detectability, lies beyond near-term depth budgets, so the circuit acts on a compressed representation (Gupta et al., 2025; Mari et al., 2020; Singh et al., 2026). The encoding step, rather than the circuit, is therefore where progress for imaging applications is most needed.

\hypertarget{what-the-resolution-analysis-establishes-and-what-remains-open}{%
\subsection{4.2 What the resolution analysis establishes and what remains open}\label{what-the-resolution-analysis-establishes-and-what-remains-open}}

\textbf{Established.} For amplitude encoding of mammographic pixels, the depth required at resolutions that preserve lesion detectability exceeds an assumed near-term ceiling of \(10^{4}\) by more than two orders of magnitude: it is 136× already at 371 × 442 pixels, where the simulated microcalcifications are no longer detectable, and 5,655× at the median full-field digital mammogram (Chan et al., 1987, 1994; Karssemeijer et al., 1993; Suryanarayanan et al., 2007). At a ceiling of \(10^{6}\) the median full-field mammogram would still need 57× the depth, so encoding efficiency and circuit depth advance together.

\textbf{Open.} The analysis concerns amplitude encoding and classical pixels. BreastMNIST is breast ultrasound at 28 × 28, so Arm R's learning result concerns the small-data regime rather than mammography, and a mammography learning experiment at native resolution requires a large labelled clinical corpus (Al-Dhabyani et al., 2020; McKinney et al., 2020). Theory identifies quantum data held coherently in a quantum memory as a route to provable learning separations (Huang et al., 2022); in breast imaging that route would require a quantum sensor in the acquisition chain. Supplementary Note 2 reports a small quantum-data benchmark and the test-set size it would need.

\hypertarget{relation-to-the-published-literature}{%
\subsection{4.3 Relation to the published literature}\label{relation-to-the-published-literature}}

\textbf{Parity at small heads.} Matched head-swaps on medical images (Duong et al., 2026; Huang et al., 2026; Kölle et al., 2024) and leakage-controlled kernel benchmarks (Hashmi et al., 2026) set the standard of comparison used in Arms I and M. Here the hybrid head was level on quadratic weighted kappa (+0.0151) and behind on macro-AUROC (−0.0160) at two seeds, and the fusion head showed no significant difference (ΔAUROC −0.0063 {[}−0.0132, +0.0006{]}). Xie et al.~(2025) reported a smaller train--validation gap when a variational layer replaced the classifier of a Swin Transformer on mammograms; in Arm I the gap of the quantum head was not smaller (+0.0203 on macro-F1 in trial 1).

\textbf{The Arm R replication.} The re-implemented network tracks the curve reported by Anthony et al.~(2026a) (0.597 → 0.628 against 0.586 → 0.619). Arm R adds controls at a matched budget, and a 50-parameter pooled linear model is ahead at every training size. Peer-reviewed studies on BreastMNIST report small quantum convolutional models ahead of convolutional networks of equivalent architecture (Matondo-Mvula and Elleithy, 2024; Simen et al., 2024; Yurtseven, 2026), as the 56-parameter architecture-matched network trails here; classical surrogates of quantum convolutional networks (Bermejo et al., 2026) and simple baselines (Varoquaux and Cheplygina, 2022) complete the controls that such comparisons need. The conclusion about parameter efficiency therefore depends on the control, and the matched-budget design gives future quantum architectures a reproducible reference.

\textbf{Ordinal decoders.} For BI-RADS classification over five seeds, some ordinal losses raised test AUROC and macro-F1 above cross-entropy, whereas CORN did not differ significantly from it in AUROC (Litvinov et al., 2026). In Arm I the decoders of trial 2 did not raise the test scores of either head. The decoder was chosen anew for each run on the validation rows, so the trial does not isolate the effect of a decoder.

\textbf{Depth against resolution.} A depth law linear in pixel count is what exact state-preparation theory predicts (Möttönen et al., 2005; Plesch and Brukner, 2011; Shende et al., 2006); the fitted constant (8.2886 per pixel) is specific to this compiler and backend model. Approximate encodings reduce depth at a cost in fidelity (Green and Wang, 2026; Jobst et al., 2024; Nakaji et al., 2022), and whether they preserve lesion-scale detail in mammograms is open. Published detectability studies vary pixel size near native detector resolution (Chan et al., 1987, 1994; Quintana et al., 2023; Suryanarayanan et al., 2007), whereas the 371 × 442 condition is a whole-image matrix at which amplitude encoding needs 136 times the assumed executable depth.

\textbf{What this evaluation offers.} For readers who assess imaging-AI methods, the elements used here, namely matched classical baselines, paired seeds, the replication of a recently reported model and a resource estimate for encoding images, show where a reported difference comes from and what encoding an image would cost; the comparisons are benchmarks on public data in exact classical simulation.

\hypertarget{positioning-within-a-framework-for-quantum-advantage}{%
\subsection{4.4 Positioning within a framework for quantum advantage}\label{positioning-within-a-framework-for-quantum-advantage}}

Within the framework of Lanes et al.~(2025) this is a criterion (ii) study of accuracy against strong classical baselines. Criterion (i), validated correctness of a quantum computation's output, concerns hardware execution: the exact statevector results here are noise-free reference values against which hardware runs of the same circuits can be validated. Efficiency and cost, which depend on data loading (Biamonte et al., 2017; Jaques and Rattew, 2025), lie outside this simulation study. The framework notes that a variational energy is a one-sided bound, whereas a test-set AUC is a noisy estimate without such a guarantee. The statistical practice used here, with paired comparisons over 20 seeds or repetitions in Arms M and R, matched classical controls and reporting of means rather than the best of several runs, is offered as a step towards closing that gap for learning tasks (Bouthillier et al., 2021; Gupta et al., 2025).

\hypertarget{outlook}{%
\subsection{4.5 Outlook}\label{outlook}}

Three developments would change the resource picture for imaging: encodings whose transpiled depth grows sublinearly in pixel count, fault-tolerant hardware at the scale that rich feature maps require, and quantum sensors that supply quantum data from the acquisition chain itself (Araujo et al., 2021; Green and Wang, 2026; Jobst et al., 2024; Nakaji et al., 2022; Zhang et al., 2022). In the near term, hybrid heads acting on compact, low-dimensional representations are the most practical setting. Section 3.6 gives two design choices for them, the encoding, which fixes the function class, and the entangling layout, which decides which features interact, and the benchmarking practice used here, with matched classical controls, paired seeds, confound gates and calibrated outputs, transfers directly to it (Hashmi et al., 2026; Huang et al., 2026).

\hypertarget{limitations-and-future-work}{%
\subsection{4.6 Limitations and future work}\label{limitations-and-future-work}}

\begin{enumerate}
\def\labelenumi{\arabic{enumi}.}
\tightlist
\item
  \textbf{Statistical power.} Arm I ran two seeds, so its comparisons are descriptive, and in Arm M resolving the sensitivity difference would need about 50 paired seeds. No minimum detectable effect was fixed in advance for any arm, so each parity result means that no difference was detected at the available power (Altman and Bland, 1995; Card et al., 2020). Future comparisons should fix the minimum detectable effect before training and size the number of seeds against the headroom above the geometry floor, which on the hardest task is about 0.12 (Supplementary Note 1) (Card et al., 2020; Obuchowski, 1998; Tripathi et al., 2026).
\item
  \textbf{Data and scoring of Arm I.} The 3,218 rows show 1,727 different image crops, so the training and test sets hold fewer different images than rows, and some rows show another view or the other breast than their label describes. Both heads received the same crops and labels. In trial 2 the two heads of a pair have different decoders and three different training settings, and the training score covers rows that were not used for training. A repeat should store one crop per row, fix one decoder and one set of training settings for both heads before training, and score the rows used for training.
\item
  \textbf{Reproducibility.} The programs that ran the trials of Arms I and M are not archived. Arm I is reported from archived run outputs. For its trial 2 the layer sizes, the settings and the test predictions survive with the checkpoints and are released; the gates come from a notebook of the same series, which has another classical head and reads out two qubits only, and a runner built from it did not reproduce the archived values of the mass task. Arm M is reported from the summary tables of the 20-seed sweep, with its circuit from the notes of a pilot trial, and absolute performance on its benchmark varied between runs. The splits of Arm R follow from the seeds in the released code. Re-running Arms I and M under a single released pipeline, with split files and per-seed tables, is the main item of future work.
\item
  \textbf{Scope of the resolution analysis.} The executable-depth ceiling of \(10^{4}\) is an assumed reference point, and the conclusion holds at \(10^{6}\) (57× for the median full-field mammogram) (Haghshenas et al., 2026; Kim et al., 2023). The ceiling applies to total transpiled depth, whereas published hardware executions are reported in two-qubit gate counts and layers, so the comparison with them is indicative (Kim et al., 2023). The detectability figures come from a separate, unpublished measurement on simulated microcalcifications in a 12-bit acquisition, whose observer model is not reported here, and depth was not recorded in the two head-swap arms, so all depth figures come from the transpilations of Arm R, measured up to 32×32 pixels and extrapolated to clinical sizes. The analysis covers amplitude encoding: angle encoding is limited by qubit count instead, and other encodings are untested (Amankwah et al., 2022; Le et al., 2011; Lisnichenko and Protasov, 2023; Zhang et al., 2013). Detectability measurements on clinical lesions and depth measurements for further encodings would extend it (Badano et al., 2018).
\item
  \textbf{Modality and confounds.} BreastMNIST is 28 × 28 breast ultrasound, so Arm R's learning result concerns the small-data regime rather than mammography. Confound gates were run for Arm I only, after the trials, and one of the multimodal clinical fields is a site identifier that was not ablated. A gated benchmark on native-resolution mammography is the natural next study.
\end{enumerate}

\hypertarget{conclusions}{%
\section{5. Conclusions}\label{conclusions}}

In three matched, paired comparisons on breast-imaging tasks, the differences between variational quantum heads and classical heads with matched inputs were small and descriptive at two seeds and, in AUROC, not detected at 20 seeds, and in the matched-budget replication a 50-parameter classical control was ahead at every training size, which gives future quantum architectures a reproducible reference. For amplitude encoding, the resolution analysis shows where progress is needed: at resolutions that preserve microcalcification detectability, the transpiled depth needed to encode a mammogram lies more than two orders of magnitude beyond an assumed near-term ceiling, so near-term circuits act on compressed representations and efficient image encoding is the key design challenge. Future evaluations of quantum models for imaging should fix a minimum detectable effect before training, include matched classical controls and paired seeds, and report the cost of encoding the image.

\hypertarget{data-and-code-availability}{%
\section{6. Data and code availability}\label{data-and-code-availability}}

This is version 2 of the preprint arXiv:2612.06503. Version 1 described the following points differently: the image crops, the two heads, the training settings and the generalisation gap of Arm I, the stored features of Arm M, and the circuit layout and the controls of Arm R (Sections 2.1 to 2.4 and 3.3 to 3.5).

\textbf{Data.} CBIS-DDSM (Lee et al., 2017) is available from The Cancer Imaging Archive (Sawyer-Lee et al., 2016); the RSNA Screening Mammography Breast Cancer Detection dataset (Carr et al., 2022; Trivedi et al., 2026) is available under the challenge data licence; and BreastMNIST, derived from a breast-ultrasound dataset (Al-Dhabyani et al., 2020), is distributed with MedMNIST (Yang et al., 2023, 2024). Dataset access dates are not recorded in the archived outputs. Image dimensions of the proprietary corpus come from a DICOM header survey of 2,996 files; only the derived dimensions are released. The result files quoted in this article are available from Zenodo at \url{https://doi.org/10.5281/zenodo.25680828}. They comprise the per-cell results of both BI-RADS trials (72 rows each) and their aggregations; the confound-gate results with their fold files and manifests, and the floor comparison; the Arm R results for both layouts of the quantum network (100 rows each) and the paired tests (20 comparisons each); the transpilation measurements, resource table and depth-law fit; the Arm M summary values; and the power check of Supplementary Note 2. Released as well are the list of the 3,218 rows of Arm I with the crop and the set of each row, the patient lists of its training subsets and, for each run of its trial 2, the settings, the layer sizes, the course of the training and the test predictions. The per-seed tables and the split files of Arm M are not released. The study protocols are available to editors and reviewers on request.

\textbf{Code.} The following code is released with the data: the Arm R matched-budget harness and the program for the published layout of its quantum network; the aggregation script for the BI-RADS trials; the confound-gate diagnostic script; the archived Arm I mass-task notebook and script, with a fraction runner and a fixed-split check; the scripts written for this article, which compute the floor margins and the power check, fit the depth law and regenerate the plots of Figs. 1--3 from the released files; scripts that check the Arm I result files and checkpoint records (Sections 2.1 and 3.3), compute the bootstrap interval (Section 3.3) and check the amplitude-encoded circuits (Section 3.6); and a requirements file, a run script and a README that maps each script to the tables and figures it produces. The programs that ran the trials of Arms I and M are not archived and are not part of the release.

\hypertarget{credit-authorship-contribution-statement}{%
\section{CRediT authorship contribution statement}\label{credit-authorship-contribution-statement}}

\textbf{Rana Saad:} Investigation, Software, Validation, Data curation, Writing -- review \& editing. \textbf{Achraf Toufah:} Software, Resources, Writing -- review \& editing. \textbf{Moulay Youssef El Hafidi:} Conceptualization, Methodology, Formal analysis, Supervision, Writing -- original draft, Writing -- review \& editing.

\hypertarget{declaration-of-competing-interest}{%
\section{Declaration of competing interest}\label{declaration-of-competing-interest}}

All authors are employees of Qanary Inc., a company developing mammography screening software. M.Y.E.H. and A.T. hold shares in the company and are named inventors on a pending patent application concerning input-integrity gating. The authors declare no other competing interests.

\hypertarget{funding}{%
\section{Funding}\label{funding}}

This work was supported by Qanary Inc.~internal funds.

\hypertarget{ethics-statement}{%
\section{Ethics statement}\label{ethics-statement}}

This study used publicly available, de-identified datasets (CBIS-DDSM, RSNA-2023 and BreastMNIST) and, for the resolution analysis, image dimensions read from DICOM headers of a proprietary corpus. No new patient data were collected and no ethics approval was required.

\hypertarget{acknowledgements}{%
\section{Acknowledgements}\label{acknowledgements}}

The authors thank Menna Magdy, a former member of the team, for running the multimodal trials of Arm M, and the creators and maintainers of the public datasets analysed here.

\hypertarget{declaration-of-generative-ai-and-ai-assisted-technologies-in-the-manuscript-preparation-process}{%
\section{Declaration of generative AI and AI-assisted technologies in the manuscript preparation process}\label{declaration-of-generative-ai-and-ai-assisted-technologies-in-the-manuscript-preparation-process}}

During the preparation of this work the authors used Claude (Anthropic) to draft the Related work subsection, the description of the circuits (Sections 2.4 and 3.6) and the added citations, to edit text and to prepare the submission files. After using this tool, the authors reviewed and edited the content as needed and take full responsibility for the content of the published article.

\section*{References}
{\small\setstretch{1.0}\begin{list}{}{\setlength{\leftmargin}{1.6em}\setlength{\itemindent}{-1.6em}\setlength{\itemsep}{2pt}\setlength{\parsep}{0pt}}
\item Aaronson, S., 2015. Read the fine print. Nat. Phys. 11, 291--293. \url{https://doi.org/10.1038/nphys3272}
\item Akselrod-Ballin, A., Chorev, M., Shoshan, Y., Spiro, A., Hazan, A., Melamed, R., Barkan, E., Herzel, E., Naor, S., Karavani, E., Koren, G., Goldschmidt, Y., Shalev, V., Rosen-Zvi, M., Guindy, M., 2019. Predicting breast cancer by applying deep learning to linked health records and mammograms. Radiology 292, 331--342. \url{https://doi.org/10.1148/radiol.2019182622}
\item Al-Dhabyani, W., Gomaa, M., Khaled, H., Fahmy, A., 2020. Dataset of breast ultrasound images. Data Brief 28, 104863. \url{https://doi.org/10.1016/j.dib.2019.104863}
\item Altman, D.G., Bland, J.M., 1995. Statistics notes: Absence of evidence is not evidence of absence. BMJ 311, 485. \url{https://doi.org/10.1136/bmj.311.7003.485}
\item Amankwah, M.G., Camps, D., Bethel, E.W., Van Beeumen, R., Perciano, T., 2022. Quantum pixel representations and compression for n-dimensional images. Sci. Rep.~12, 7712. \url{https://doi.org/10.1038/s41598-022-11024-y}
\item Anthony, L., Burov, A., Piro, N., Dal Peraro, M., Javerzac, C., 2026a. Experimental evidence of generalization in quantum machine learning in small-data regime. arXiv:2609.24666v1 {[}preprint{]}. \url{https://doi.org/10.48550/arXiv.2609.24666}
\item {[}dataset{]} Anthony, L., Burov, A., Piro, N., Dal Peraro, M., Javerzac, C., 2026b. Results data for: Experimental evidence of generalization in quantum machine learning in small-data regime. Zenodo. \url{https://doi.org/10.5281/zenodo.22820877}
\item Araujo, I.F., Park, D.K., Petruccione, F., da Silva, A.J., 2021. A divide-and-conquer algorithm for quantum state preparation. Sci. Rep.~11, 6329. \url{https://doi.org/10.1038/s41598-021-85474-1}
\item Aswiga, R.V., Sridevi, S., Indira, B., 2024. Leveraging quantum kernel support vector machine for breast cancer diagnosis from digital breast tomosynthesis images. Quantum Mach. Intell. 6, 40. \url{https://doi.org/10.1007/s42484-024-00170-3}
\item Azevedo, V., Silva, C., Dutra, I., 2022. Quantum transfer learning for breast cancer detection. Quantum Mach. Intell. 4, 5. \url{https://doi.org/10.1007/s42484-022-00062-4}
\item Badano, A., Graff, C.G., Badal, A., Sharma, D., Zeng, R., Samuelson, F.W., Glick, S.J., Myers, K.J., 2018. Evaluation of digital breast tomosynthesis as replacement of full-field digital mammography using an in silico imaging trial. JAMA Netw. Open 1, e185474. \url{https://doi.org/10.1001/jamanetworkopen.2018.5474}
\item Barrett, H.H., Yao, J., Rolland, J.P., Myers, K.J., 1993. Model observers for assessment of image quality. Proc. Natl. Acad. Sci. U.S.A. 90, 9758--9765. \url{https://doi.org/10.1073/pnas.90.21.9758}
\item Benedetti, M., Lloyd, E., Sack, S., Fiorentini, M., 2019. Parameterized quantum circuits as machine learning models. Quantum Sci. Technol. 4, 043001. \url{https://doi.org/10.1088/2058-9565/ab4eb5}
\item Berg, W.A., Campassi, C., Langenberg, P., Sexton, M.J., 2000. Breast Imaging Reporting and Data System: inter- and intraobserver variability in feature analysis and final assessment. Am. J. Roentgenol. 174, 1769--1777. \url{https://doi.org/10.2214/ajr.174.6.1741769}
\item Bergholm, V., Izaac, J., Schuld, M., Gogolin, C., Ahmed, S., Ajith, V., Alam, M.S., Alonso-Linaje, G., AkashNarayanan, B., Asadi, A., Arrazola, J.M., Azad, U., Banning, S., Blank, C., Bromley, T.R., Cordier, B.A., Ceroni, J., Delgado, A., Di Matteo, O., Dusko, A., Garg, T., Guala, D., Hayes, A., Hill, R., Ijaz, A., Isacsson, T., Ittah, D., Jahangiri, S., Jain, P., Jiang, E., Khandelwal, A., Kottmann, K., Lang, R.A., Lee, C., Loke, T., Lowe, A., McKiernan, K., Meyer, J.J., Montañez-Barrera, J.A., Moyard, R., Niu, Z., O'Riordan, L.J., Oud, S., Panigrahi, A., Park, C.-Y., Polatajko, D., Quesada, N., Roberts, C., Sá, N., Schoch, I., Shi, B., Shu, S., Sim, S., Singh, A., Strandberg, I., Soni, J., Száva, A., Thabet, S., Vargas-Hernández, R.A., Vincent, T., Vitucci, N., Weber, M., Wierichs, D., Wiersema, R., Willmann, M., Wong, V., Zhang, S., Killoran, N., 2022. PennyLane: automatic differentiation of hybrid quantum-classical computations. arXiv:1811.04968 {[}preprint{]}. \url{https://doi.org/10.48550/arXiv.1811.04968}
\item Bermejo, P., Braccia, P., Rudolph, M.S., Holmes, Z., Cincio, L., Cerezo, M., 2026. Quantum convolutional neural networks are effectively classically simulable. PRX Quantum 7, 020304. \url{https://doi.org/10.1103/8qt9-72ts}
\item Biamonte, J., Wittek, P., Pancotti, N., Rebentrost, P., Wiebe, N., Lloyd, S., 2017. Quantum machine learning. Nature 549, 195--202. \url{https://doi.org/10.1038/nature23474}
\item Bouthillier, X., Delaunay, P., Bronzi, M., Trofimov, A., Nichyporuk, B., Szeto, J., Mohammadi Sepahvand, N., Raff, E., Madan, K., Voleti, V., Ebrahimi Kahou, S., Michalski, V., Arbel, T., Pal, C., Varoquaux, G., Vincent, P., 2021. Accounting for variance in machine learning benchmarks, in: Smola, A., Dimakis, A., Stoica, I. (Eds.), Proceedings of Machine Learning and Systems 3 (MLSys 2021). pp.~747--769. \url{https://proceedings.mlsys.org/paper_files/paper/2021/hash/0184b0cd3cfb185989f858a1d9f5c1eb-Abstract.html}
\item Brenner, H., Kliebsch, U., 1996. Dependence of weighted kappa coefficients on the number of categories. Epidemiology 7, 199--202. \url{https://doi.org/10.1097/00001648-199603000-00016}
\item Burgess, A.E., 1999. The Rose model, revisited. J. Opt. Soc. Am. A 16, 633--646. \url{https://doi.org/10.1364/JOSAA.16.000633}
\item Byrt, T., Bishop, J., Carlin, J.B., 1993. Bias, prevalence and kappa. J. Clin. Epidemiol. 46, 423--429. \url{https://doi.org/10.1016/0895-4356(93)90018-V}
\item Cao, W., Mirjalili, V., Raschka, S., 2020. Rank consistent ordinal regression for neural networks with application to age estimation. Pattern Recognit. Lett. 140, 325--331. \url{https://doi.org/10.1016/j.patrec.2020.11.008}
\item Card, D., Henderson, P., Khandelwal, U., Jia, R., Mahowald, K., Jurafsky, D., 2020. With little power comes great responsibility, in: Proceedings of the 2020 Conference on Empirical Methods in Natural Language Processing (EMNLP). Association for Computational Linguistics, pp.~9263--9274. \url{https://doi.org/10.18653/v1/2020.emnlp-main.745}
\item Caro, M.C., Huang, H.-Y., Cerezo, M., Sharma, K., Sornborger, A., Cincio, L., Coles, P.J., 2022. Generalization in quantum machine learning from few training data. Nat. Commun. 13, 4919. \url{https://doi.org/10.1038/s41467-022-32550-3}
\item {[}dataset{]} Carr, C., Kitamura, F.C., Kalpathy-Cramer, J., Ball, R.L., Trivedi, H., Frazer, H., Vazirabad, M., Andriole, K., Mongan, J., Chen, Y., 2022. Radiological Society of North America - Screening Mammography Breast Cancer Detection (RSNA-SMBC) Dataset. Radiological Society of North America. \url{https://doi.org/10.1148/dataset.smbc.2024}
\item Cerezo, M., Larocca, M., García-Martín, D., Diaz, N.L., Braccia, P., Fontana, E., Rudolph, M.S., Bermejo, P., Ijaz, A., Thanasilp, S., Anschuetz, E.R., Holmes, Z., 2025. Does provable absence of barren plateaus imply classical simulability? Nat. Commun. 16, 7907. \url{https://doi.org/10.1038/s41467-025-63099-6}
\item Cerezo, M., Sone, A., Volkoff, T., Cincio, L., Coles, P.J., 2021. Cost function dependent barren plateaus in shallow parametrized quantum circuits. Nat. Commun. 12, 1791. \url{https://doi.org/10.1038/s41467-021-21728-w}
\item Chan, H.-P., Helvie, M.A., Petrick, N., Sahiner, B., Adler, D.D., Paramagul, C., Roubidoux, M.A., Blane, C.E., Joynt, L.K., Wilson, T.E., Hadjiiski, L.M., Goodsitt, M.M., 2001. Digital mammography: observer performance study of the effects of pixel size on the characterization of malignant and benign microcalcifications. Acad. Radiol. 8, 454--466. \url{https://doi.org/10.1016/S1076-6332(03)80616-5}
\item Chan, H.-P., Niklason, L.T., Ikeda, D.M., Lam, K.L., Adler, D.D., 1994. Digitization requirements in mammography: Effects on computer-aided detection of microcalcifications. Med. Phys. 21, 1203--1211. \url{https://doi.org/10.1118/1.597354}
\item Chan, H.-P., Vyborny, C.J., MacMahon, H., Metz, C.E., Doi, K., Sickles, E.A., 1987. Digital mammography. ROC studies of the effects of pixel size and unsharp-mask filtering on the detection of subtle microcalcifications. Invest. Radiol. 22, 581--589. \url{https://doi.org/10.1097/00004424-198707000-00010}
\item Cohen, J., 1968. Weighted kappa: nominal scale agreement with provision for scaled disagreement or partial credit. Psychol. Bull. 70, 213--220. \url{https://doi.org/10.1037/h0026256}
\item Collins, G.S., Moons, K.G.M., Dhiman, P., Riley, R.D., Beam, A.L., Van Calster, B., Ghassemi, M., Liu, X., Reitsma, J.B., van Smeden, M., Boulesteix, A.-L., Camaradou, J.C., Celi, L.A., Denaxas, S., Denniston, A.K., Glocker, B., Golub, R.M., Harvey, H., Heinze, G., Hoffman, M.M., Kengne, A.P., Lam, E., Lee, N., Loder, E.W., Maier-Hein, L., Mateen, B.A., McCradden, M.D., Oakden-Rayner, L., Ordish, J., Parnell, R., Rose, S., Singh, K., Wynants, L., Logullo, P., 2024. TRIPOD+AI statement: updated guidance for reporting clinical prediction models that use regression or machine learning methods. BMJ 385, e078378. \url{https://doi.org/10.1136/bmj-2023-078378}
\item Cong, I., Choi, S., Lukin, M.D., 2019. Quantum convolutional neural networks. Nat. Phys. 15, 1273--1278. \url{https://doi.org/10.1038/s41567-019-0648-8}
\item Deng, Q., Kalgaonkar, P., 2026. Quantum convolutional neural network for mammography classification, in: 2026 IEEE World AI IoT Congress (AIIoT). pp.~330--336. \url{https://doi.org/10.1109/AIIoT68874.2026.11569573}
\item Doerrich, S., Di Salvo, F., Brockmann, J., Ledig, C., 2025. Rethinking model prototyping through the MedMNIST+ dataset collection. Sci. Rep.~15, 7669. \url{https://doi.org/10.1038/s41598-025-92156-9}
\item D'Orsi, C.J., Sickles, E.A., Mendelson, E.B., Morris, E.A., 2013. ACR BI-RADS Atlas, Breast Imaging Reporting and Data System, 5th ed.~American College of Radiology, Reston, VA.
\item Duong, T.-L., Maswita, P.W., Sumaryada, T., Yani, S., Duong, T.-T., Omer, H., Tamam, N., Sulieman, A., 2026. Does the quantum layer help? A leakage-aware benchmark of hybrid quantum--classical models for brain tumor MRI classification. Diagnostics 16, 3485. \url{https://doi.org/10.3390/diagnostics16213485}
\item Flöther, F.F., 2023. The state of quantum computing applications in health and medicine. Res. Dir. Quantum Technol. 1, e10. \url{https://doi.org/10.1017/qut.2023.4}
\item Frank, E., Hall, M., 2001. A simple approach to ordinal classification, in: Machine Learning: ECML 2001, Lecture Notes in Computer Science. Springer, Berlin, Heidelberg, pp.~145--156. \url{https://doi.org/10.1007/3-540-44795-4_13}
\item Gil-Fuster, E., Eisert, J., Bravo-Prieto, C., 2024. Understanding quantum machine learning also requires rethinking generalization. Nat. Commun. 15, 2277. \url{https://doi.org/10.1038/s41467-024-45882-z}
\item Giovannetti, V., Lloyd, S., Maccone, L., 2008. Quantum random access memory. Phys. Rev.~Lett. 100, 160501. \url{https://doi.org/10.1103/physrevlett.100.160501}
\item Green, J., Wang, J., 2026. Quantum encoding of functions and images with matrix product states. Phys. Rev.~A 113, 052616. \url{https://doi.org/10.1103/1mn6-j57y}
\item Gupta, R.S., Wood, C.E., Engstrom, T., Pole, J.D., Shrapnel, S., 2025. A systematic review of quantum machine learning for digital health. npj Digit. Med. 8, 237. \url{https://doi.org/10.1038/s41746-025-01597-z}
\item Haghshenas, R., Chertkov, E., Mills, M., Kadow, W., Lin, S.-H., Chen, Y.H., Cade, C., Niesen, I., Begušić, T., Rudolph, M.S., Cirstoiu, C., Hémery, K., Mc Keever, C., Lubasch, M., Granet, E., Baldwin, C.H., Bartolotta, J.P., Bohn, M., Burau, J.J., Cline, J., DeCross, M., Dreiling, J.M., Foltz, C., Francois, D., Gaebler, J.P., Gilbreth, C.N., Gray, J., Gresh, D., Hall, A., Hankin, A., Hansen, A., Hewitt, N., Holliman, C.A., Hutson, R.B., Iqbal, M., Kotibhaskar, N., Lehman, E., Lucchetti, D., Madjarov, I.S., Mayer, K., Milne, A.R., Moses, S.A., Neyenhuis, B., Park, G., Perry, A.R., Ponsioen, B., Schecter, M., Siegfried, P.E., Stephen, D.T., Tiemann, B.G., Urmey, M.D., Walker, J., Potter, A.C., Hayes, D., Chan, G.K.-L., Pollmann, F., Knap, M., Dreyer, H., Foss-Feig, M., 2026. Digital quantum magnetism on a trapped-ion quantum computer. Nature 653, 56--62. \url{https://doi.org/10.1038/s41586-026-10445-3}
\item Hashmi, M.U., Hashmi, M.A., Ali, M., Sarwar, R., 2026. Do quantum kernels improve medical image classification? A leakage-controlled benchmark against classical RBF-SVM. J. Imaging Inform. Med. \url{https://doi.org/10.1007/s10278-026-02270-x}
\item Havlíček, V., Córcoles, A.D., Temme, K., Harrow, A.W., Kandala, A., Chow, J.M., Gambetta, J.M., 2019. Supervised learning with quantum-enhanced feature spaces. Nature 567, 209--212. \url{https://doi.org/10.1038/s41586-019-0980-2}
\item He, K., Zhang, X., Ren, S., Sun, J., 2016. Deep residual learning for image recognition, in: 2016 IEEE Conference on Computer Vision and Pattern Recognition (CVPR). IEEE, pp.~770--778. \url{https://doi.org/10.1109/CVPR.2016.90}
\item He, X., Park, S., 2013. Model observers in medical imaging research. Theranostics 3, 774--786. \url{https://doi.org/10.7150/thno.5138}
\item Huang, H.-Y., Broughton, M., Cotler, J., Chen, S., Li, J., Mohseni, M., Neven, H., Babbush, R., Kueng, R., Preskill, J., McClean, J.R., 2022. Quantum advantage in learning from experiments. Science 376, 1182--1186. \url{https://doi.org/10.1126/science.abn7293}
\item Huang, H.-Y., Broughton, M., Mohseni, M., Babbush, R., Boixo, S., Neven, H., McClean, J.R., 2021. Power of data in quantum machine learning. Nat. Commun. 12, 2631. \url{https://doi.org/10.1038/s41467-021-22539-9}
\item Huang, K., Xu, M., Wang, Y., 2026. Quantum machine learning for image classification: A controlled benchmark. Proc. AAAI Symp. Ser. 10, 766--773. \url{https://doi.org/10.1609/aaaiss.v10i1.43487}
\item Huang, S.-C., Pareek, A., Seyyedi, S., Banerjee, I., Lungren, M.P., 2020. Fusion of medical imaging and electronic health records using deep learning: A systematic review and implementation guidelines. npj Digit. Med. 3, 136. \url{https://doi.org/10.1038/s41746-020-00341-z}
\item Hur, T., Kim, L., Park, D.K., 2022. Quantum convolutional neural network for classical data classification. Quantum Mach. Intell. 4, 3. \url{https://doi.org/10.1007/s42484-021-00061-x}
\item Iten, R., Colbeck, R., Kukuljan, I., Home, J., Christandl, M., 2016. Quantum circuits for isometries. Phys. Rev.~A 93, 032318. \url{https://doi.org/10.1103/physreva.93.032318}
\item Jaques, S., Rattew, A.G., 2025. QRAM: A survey and critique. Quantum 9, 1922. \url{https://doi.org/10.22331/q-2025-12-02-1922}
\item Javadi-Abhari, A., Treinish, M., Krsulich, K., Wood, C.J., Lishman, J., Gacon, J., Martiel, S., Nation, P.D., Bishop, L.S., Cross, A.W., Johnson, B.R., Gambetta, J.M., 2024. Quantum computing with Qiskit. arXiv:2405.08810 {[}preprint{]}. \url{https://doi.org/10.48550/arXiv.2405.08810}
\item Jobst, B., Shen, K., Riofrío, C.A., Shishenina, E., Pollmann, F., 2024. Efficient MPS representations and quantum circuits from the Fourier modes of classical image data. Quantum 8, 1544. \url{https://doi.org/10.22331/q-2024-12-03-1544}
\item Kapoor, S., Cantrell, E.M., Peng, K., Pham, T.H., Bail, C.A., Gundersen, O.E., Hofman, J.M., Hullman, J., Lones, M.A., Malik, M.M., Nanayakkara, P., Poldrack, R.A., Raji, I.D., Roberts, M., Salganik, M.J., Serra-Garcia, M., Stewart, B.M., Vandewiele, G., Narayanan, A., 2024. REFORMS: consensus-based recommendations for machine-learning-based science. Sci. Adv. 10, eadk3452. \url{https://doi.org/10.1126/sciadv.adk3452}
\item Karssemeijer, N., Frieling, J.T.M., Hendriks, J.H.C.L., 1993. Spatial resolution in digital mammography. Invest. Radiol. 28, 413--419. \url{https://doi.org/10.1097/00004424-199305000-00005}
\item Kim, Y., Eddins, A., Anand, S., Wei, K.X., van den Berg, E., Rosenblatt, S., Nayfeh, H., Wu, Y., Zaletel, M., Temme, K., Kandala, A., 2023. Evidence for the utility of quantum computing before fault tolerance. Nature 618, 500--505. \url{https://doi.org/10.1038/s41586-023-06096-3}
\item Kölle, M., Maurer, J., Altmann, P., Sünkel, L., Stein, J., Linnhoff-Popien, C., 2024. Disentangling quantum and classical contributions in hybrid quantum machine learning architectures, in: Proceedings of the 16th International Conference on Agents and Artificial Intelligence (ICAART 2024). SciTePress, pp.~649--656. \url{https://doi.org/10.5220/0012381600003636}
\item Landman, J., Mathur, N., Li, Y.Y., Strahm, M., Kazdaghli, S., Prakash, A., Kerenidis, I., 2022. Quantum methods for neural networks and application to medical image classification. Quantum 6, 881. \url{https://doi.org/10.22331/q-2022-12-22-881}
\item Lanes, O., Beji, M., Córcoles, A.D., Dalyac, C., Gambetta, J.M., Henriet, L., Javadi-Abhari, A., Kandala, A., Mezzacapo, A., Porter, C., Sheldon, S., Watrous, J., Zoufal, C., Dauphin, A., Peropadre, B., 2025. A framework for quantum advantage. arXiv:2506.20658 {[}preprint{]}. \url{https://doi.org/10.48550/arXiv.2506.20658}
\item Larocca, M., Thanasilp, S., Wang, S., Sharma, K., Biamonte, J., Coles, P.J., Cincio, L., McClean, J.R., Holmes, Z., Cerezo, M., 2025. Barren plateaus in variational quantum computing. Nat. Rev.~Phys. 7, 174--189. \url{https://doi.org/10.1038/s42254-025-00813-9}
\item LaRose, R., Coyle, B., 2020. Robust data encodings for quantum classifiers. Phys. Rev.~A 102, 032420. \url{https://doi.org/10.1103/physreva.102.032420}
\item Le, P.Q., Dong, F., Hirota, K., 2011. A flexible representation of quantum images for polynomial preparation, image compression, and processing operations. Quantum Inf. Process. 10, 63--84. \url{https://doi.org/10.1007/s11128-010-0177-y}
\item Lee, R.S., Gimenez, F., Hoogi, A., Miyake, K.K., Gorovoy, M., Rubin, D.L., 2017. A curated mammography data set for use in computer-aided detection and diagnosis research. Sci. Data 4, 170177. \url{https://doi.org/10.1038/sdata.2017.177}
\item Lisnichenko, M., Protasov, S., 2023. Quantum image representation: A review. Quantum Mach. Intell. 5, 2. \url{https://doi.org/10.1007/s42484-022-00089-7}
\item Litvinov, A., Ushakov, E., Senotrusova, S., Lukianov, K., Markin, Y., Mikhailova, L., Karpulevich, E., 2026. Clinically aware learning: ordinal loss improves medical image classifiers. J. Clin. Med. 15, 365. \url{https://doi.org/10.3390/jcm15010365}
\item Lu, S., Kanász-Nagy, M., Kukuljan, I., Cirac, J.I., 2025. Tensor networks and efficient descriptions of classical data. Phys. Rev.~A 111, 032409. \url{https://doi.org/10.1103/physreva.111.032409}
\item Maidment, A.D.A., Fahrig, R., Yaffe, M.J., 1993. Dynamic range requirements in digital mammography. Med. Phys. 20, 1621--1633. \url{https://doi.org/10.1118/1.596949}
\item Mari, A., Bromley, T.R., Izaac, J., Schuld, M., Killoran, N., 2020. Transfer learning in hybrid classical-quantum neural networks. Quantum 4, 340. \url{https://doi.org/10.22331/q-2020-10-09-340}
\item Matondo-Mvula, N., Elleithy, K., 2024. Breast cancer detection with quanvolutional neural networks. Entropy 26, 630. \url{https://doi.org/10.3390/e26080630}
\item McClean, J.R., Boixo, S., Smelyanskiy, V.N., Babbush, R., Neven, H., 2018. Barren plateaus in quantum neural network training landscapes. Nat. Commun. 9, 4812. \url{https://doi.org/10.1038/s41467-018-07090-4}
\item McKinney, S.M., Sieniek, M., Godbole, V., Godwin, J., Antropova, N., Ashrafian, H., Back, T., Chesus, M., Corrado, G.S., Darzi, A., Etemadi, M., Garcia-Vicente, F., Gilbert, F.J., Halling-Brown, M., Hassabis, D., Jansen, S., Karthikesalingam, A., Kelly, C.J., King, D., Ledsam, J.R., Melnick, D., Mostofi, H., Peng, L., Reicher, J.J., Romera-Paredes, B., Sidebottom, R., Suleyman, M., Tse, D., Young, K.C., De Fauw, J., Shetty, S., 2020. International evaluation of an AI system for breast cancer screening. Nature 577, 89--94. \url{https://doi.org/10.1038/s41586-019-1799-6}
\item Mitarai, K., Negoro, M., Kitagawa, M., Fujii, K., 2018. Quantum circuit learning. Phys. Rev.~A 98, 032309. \url{https://doi.org/10.1103/PhysRevA.98.032309}
\item Möttönen, M., Vartiainen, J.J., Bergholm, V., Salomaa, M.M., 2005. Transformation of quantum states using uniformly controlled rotations. Quantum Inf. Comput. 5, 467--473. \url{https://doi.org/10.26421/qic5.6-5}
\item Nakaji, K., Uno, S., Suzuki, Y., Raymond, R., Onodera, T., Tanaka, T., Tezuka, H., Mitsuda, N., Yamamoto, N., 2022. Approximate amplitude encoding in shallow parameterized quantum circuits and its application to financial market indicators. Phys. Rev.~Res. 4, 023136. \url{https://doi.org/10.1103/physrevresearch.4.023136}
\item Nguyen, H.T., Nguyen, H.Q., Pham, H.H., Lam, K., Le, L.T., Dao, M., Vu, V., 2023. VinDr-Mammo: A large-scale benchmark dataset for computer-aided diagnosis in full-field digital mammography. Sci. Data 10, 277. \url{https://doi.org/10.1038/s41597-023-02100-7}
\item Niu, Z., Zhou, M., Wang, L., Gao, X., Hua, G., 2016. Ordinal regression with multiple output CNN for age estimation, in: 2016 IEEE Conference on Computer Vision and Pattern Recognition (CVPR). IEEE, pp.~4920--4928. \url{https://doi.org/10.1109/CVPR.2016.532}
\item Obuchowski, N.A., 1998. Sample size calculations in studies of test accuracy. Stat. Methods Med. Res. 7, 371--392. \url{https://doi.org/10.1191/096228098678080061}
\item Pérez-Salinas, A., Cervera-Lierta, A., Gil-Fuster, E., Latorre, J.I., 2020. Data re-uploading for a universal quantum classifier. Quantum 4, 226. \url{https://doi.org/10.22331/q-2020-02-06-226}
\item Pesah, A., Cerezo, M., Wang, S., Volkoff, T., Sornborger, A.T., Coles, P.J., 2021. Absence of barren plateaus in quantum convolutional neural networks. Phys. Rev.~X 11, 041011. \url{https://doi.org/10.1103/PhysRevX.11.041011}
\item Plesch, M., Brukner, Č., 2011. Quantum-state preparation with universal gate decompositions. Phys. Rev.~A 83, 032302. \url{https://doi.org/10.1103/physreva.83.032302}
\item Quintana, G.I., Li, Z., Vancamberg, L., Mougeot, M., Desolneux, A., Muller, S., 2023. Exploiting patch sizes and resolutions for multi-scale deep learning in mammogram image classification. Bioengineering 10, 534. \url{https://doi.org/10.3390/bioengineering10050534}
\item Ramudu, K., Saturi, S., Ramadevi, B., Radha, N., Katamreddi, H.K.P., George, A.S., Pandey, S., 2026. SQCDL-WIoT: A scalable quantum convolutional deep learning framework with wearable IoT integration for breast cancer screening. Sci. Rep.~\url{https://doi.org/10.1038/s41598-026-73447-1}
\item Robledo-Moreno, J., Motta, M., Haas, H., Javadi-Abhari, A., Jurcevic, P., Kirby, W., Martiel, S., Sharma, K., Sharma, S., Shirakawa, T., Sitdikov, I., Sun, R.-Y., Sung, K.J., Takita, M., Tran, M.C., Yunoki, S., Mezzacapo, A., 2025. Chemistry beyond the scale of exact diagonalization on a quantum-centric supercomputer. Sci. Adv. 11, eadu9991. \url{https://doi.org/10.1126/sciadv.adu9991}
\item Russakovsky, O., Deng, J., Su, H., Krause, J., Satheesh, S., Ma, S., Huang, Z., Karpathy, A., Khosla, A., Bernstein, M., Berg, A.C., Fei-Fei, L., 2015. ImageNet large scale visual recognition challenge. Int. J. Comput. Vis. 115, 211--252. \url{https://doi.org/10.1007/s11263-015-0816-y}
\item Saad, R., Toufah, A., El Hafidi, M.Y., 2026. Feature-map architecture, kernel concentration and benchmarking practice for quantum kernels on breast cancer data. arXiv:2611.32942v3 {[}preprint{]}. \url{https://doi.org/10.48550/arXiv.2611.32942}
\item {[}dataset{]} Sawyer-Lee, R., Gimenez, F., Hoogi, A., Rubin, D., 2016. Curated Breast Imaging Subset of Digital Database for Screening Mammography (CBIS-DDSM). The Cancer Imaging Archive, version 1. \url{https://doi.org/10.7937/K9/TCIA.2016.7O02S9CY}
\item Schnabel, J., Roth, M., 2025. Quantum kernel methods under scrutiny: a benchmarking study. Quantum Mach. Intell. 7, 58. \url{https://doi.org/10.1007/s42484-025-00273-5}
\item Schuirmann, D.J., 1987. A comparison of the two one-sided tests procedure and the power approach for assessing the equivalence of average bioavailability. J. Pharmacokinet. Biopharm. 15, 657--680. \url{https://doi.org/10.1007/BF01068419}
\item Schuld, M., Bocharov, A., Svore, K.M., Wiebe, N., 2020. Circuit-centric quantum classifiers. Phys. Rev.~A 101, 032308. \url{https://doi.org/10.1103/PhysRevA.101.032308}
\item Schuld, M., Sweke, R., Meyer, J.J., 2021. Effect of data encoding on the expressive power of variational quantum-machine-learning models. Phys. Rev.~A 103, 032430. \url{https://doi.org/10.1103/PhysRevA.103.032430}
\item Shaydulin, R., Wild, S.M., 2022. Importance of kernel bandwidth in quantum machine learning. Phys. Rev.~A 106, 042407. \url{https://doi.org/10.1103/PhysRevA.106.042407}
\item Shen, L., Margolies, L.R., Rothstein, J.H., Fluder, E., McBride, R., Sieh, W., 2019. Deep learning to improve breast cancer detection on screening mammography. Sci. Rep.~9, 12495. \url{https://doi.org/10.1038/s41598-019-48995-4}
\item Shende, V.V., Bullock, S.S., Markov, I.L., 2006. Synthesis of quantum-logic circuits. IEEE Trans. Comput. Aided Des. Integr. Circuits Syst. 25, 1000--1010. \url{https://doi.org/10.1109/tcad.2005.855930}
\item Shi, X., Cao, W., Raschka, S., 2023. Deep neural networks for rank-consistent ordinal regression based on conditional probabilities. Pattern Anal. Appl. 26, 941--955. \url{https://doi.org/10.1007/s10044-023-01181-9}
\item Simen, A., Flores-Garrigos, C., Hegade, N.N., Montalban, I., Vives-Gilabert, Y., Michon, E., Zhang, Q., Solano, E., Martín-Guerrero, J.D., 2024. Digital-analog quantum convolutional neural networks for image classification. Phys. Rev.~Res. 6, L042060. \url{https://doi.org/10.1103/PhysRevResearch.6.L042060}
\item Singh, G., Jin, H., Merz, K.M., Jr., 2026. Benchmarking MedMNIST dataset on real quantum hardware. Sci. Rep.~16, 9017. \url{https://doi.org/10.1038/s41598-026-35605-3}
\item Street, W.N., Wolberg, W.H., Mangasarian, O.L., 1993. Nuclear feature extraction for breast tumor diagnosis, in: Acharya, R.S., Goldgof, D.B. (Eds.), Biomedical Image Processing and Biomedical Visualization, Proceedings of SPIE. SPIE, pp.~861--870. \url{https://doi.org/10.1117/12.148698}
\item Suryanarayanan, S., Karellas, A., Vedantham, S., Sechopoulos, I., D'Orsi, C.J., 2007. Detection of simulated microcalcifications in a phantom with digital mammography: effect of pixel size. Radiology 244, 130--137. \url{https://doi.org/10.1148/radiol.2441060977}
\item Tajbakhsh, N., Shin, J.Y., Gurudu, S.R., Hurst, R.T., Kendall, C.B., Gotway, M.B., Liang, J., 2016. Convolutional neural networks for medical image analysis: Full training or fine tuning? IEEE Trans. Med. Imaging 35, 1299--1312. \url{https://doi.org/10.1109/TMI.2016.2535302}
\item Tejani, A.S., Klontzas, M.E., Gatti, A.A., Mongan, J.T., Moy, L., Park, S.H., Kahn, C.E., Jr., CLAIM 2024 Update Panel, 2024. Checklist for artificial intelligence in medical imaging (CLAIM): 2024 update. Radiol. Artif. Intell. 6, e240300. \url{https://doi.org/10.1148/ryai.240300}
\item Thakur, A., Santos Bezerra, P.C., Abhishek, Zeng, S., Zhang, K., Treptow, W., Luna, A., Dougherty, U., Kwesi, A., Huang, I.R., Bestvina, C., Garassino, M.C., Duan, F., Gokhale, Y., Duan, B., Chen, Y., Lian, Q., Bissonnette, M., Huang, J., Chen, H.J., 2025. Quantum machine learning-based electrokinetic mining for the identification of nanoparticles and exosomes with minimal training data. Bioact. Mater. 51, 414--430. \url{https://doi.org/10.1016/j.bioactmat.2025.03.023}
\item Thanasilp, S., Wang, S., Cerezo, M., Holmes, Z., 2024. Exponential concentration in quantum kernel methods. Nat. Commun. 15, 5200. \url{https://doi.org/10.1038/s41467-024-49287-w}
\item Treinish, M., Lishman, J., Bello, L., Gambetta, J., Rodríguez, D.M., Gacon, J., Marques, M., Nation, P., Wood, C.J., ewinston, Gomez, J., Chen, R., Ivrii, A., Cross, A., Krsulich, K., Wood, S., Kanazawa, N., Peña Tapia, E., Capelluto, L., Alexander, T., Arellano, E., Hamamura, I., Navarro, E., Imamichi, T., Sanchez, R., Garion, S., de la Puente González, S., Thomas, S., Rubio, J., 2026. Qiskit/qiskit: Qiskit 2.5.2. Zenodo, version 2.5.2. \url{https://doi.org/10.5281/zenodo.21923387}
\item Tripathi, A., Rasool, A., Khare, N., Jhariya, M.K., 2026. A statistically rigorous benchmark of quantum feature maps across data types. Sci. Rep.~\url{https://doi.org/10.1038/s41598-026-83414-5}
\item Trivedi, H.M., Vazirabad, M., Kitamura, F.C., Chen, Y., Frazer, H., 2026. Open-source dataset for the RSNA Screening Mammography Cancer Detection Challenge. Radiol. Artif. Intell. 8, e250375. \url{https://doi.org/10.1148/ryai.250375}
\item Tsai, K.-J., Chou, M.-C., Li, H.-M., Liu, S.-T., Hsu, J.-H., Yeh, W.-C., Hung, C.-M., Yeh, C.-Y., Hwang, S.-H., 2022. A High-Performance deep neural network model for BI-RADS classification of screening mammography. Sensors 22, 1160. \url{https://doi.org/10.3390/s22031160}
\item Varoquaux, G., 2018. Cross-validation failure: Small sample sizes lead to large error bars. NeuroImage 180, 68--77. \url{https://doi.org/10.1016/j.neuroimage.2017.06.061}
\item Varoquaux, G., Cheplygina, V., 2022. Machine learning for medical imaging: methodological failures and recommendations for the future. npj Digit. Med. 5, 48. \url{https://doi.org/10.1038/s41746-022-00592-y}
\item Wu, N., Phang, J., Park, J., Shen, Y., Huang, Z., Zorin, M., Jastrzebski, S., Fevry, T., Katsnelson, J., Kim, E., Wolfson, S., Parikh, U., Gaddam, S., Lin, L.L.Y., Ho, K., Weinstein, J.D., Reig, B., Gao, Y., Toth, H., Pysarenko, K., Lewin, A., Lee, J., Airola, K., Mema, E., Chung, S., Hwang, E., Samreen, N., Kim, S.G., Heacock, L., Moy, L., Cho, K., Geras, K.J., 2020. Deep neural networks improve radiologists' performance in breast cancer screening. IEEE Trans. Med. Imaging 39, 1184--1194. \url{https://doi.org/10.1109/TMI.2019.2945514}
\item Xie, Z., Yang, X., Zhang, S., Yang, J., Zhu, Y., Zhang, A., Sun, H., Dai, Q., Li, L., Liu, H., Ming, W., Dou, M., 2025. Quantum integration in swin transformer mitigates overfitting in breast cancer screening. Sci. Rep.~15, 31589. \url{https://doi.org/10.1038/s41598-025-17075-1}
\item Yala, A., Lehman, C., Schuster, T., Portnoi, T., Barzilay, R., 2019. A deep learning mammography-based model for improved breast cancer risk prediction. Radiology 292, 60--66. \url{https://doi.org/10.1148/radiol.2019182716}
\item Yang, J., Shi, R., Wei, D., Liu, Z., Zhao, L., Ke, B., Pfister, H., Ni, B., 2023. MedMNIST v2 - a large-scale lightweight benchmark for 2D and 3D biomedical image classification. Sci. Data 10, 41. \url{https://doi.org/10.1038/s41597-022-01721-8}
\item {[}dataset{]} Yang, J., Shi, R., Wei, D., Liu, Z., Zhao, L., Ke, B., Pfister, H., Ni, B., 2024. {[}MedMNIST+{]} 18x Standardized Datasets for 2D and 3D Biomedical Image Classification with Multiple Size Options: 28 (MNIST-Like), 64, 128, and 224. Zenodo, version 3.0. \url{https://doi.org/10.5281/zenodo.5208229}
\item Yao, X.-W., Wang, H., Liao, Z., Chen, M.-C., Pan, J., Li, J., Zhang, K., Lin, X., Wang, Z., Luo, Z., Zheng, W., Li, J., Zhao, M., Peng, X., Suter, D., 2017. Quantum image processing and its application to edge detection: theory and experiment. Phys. Rev.~X 7, 031041. \url{https://doi.org/10.1103/PhysRevX.7.031041}
\item Yurtseven, E., 2026. Parallel multi-circuit quantum feature fusion in hybrid quantum-classical convolutional neural networks for breast tumor classification, in: 2026 International Conference on Quantum Communications, Networking, and Computing (QCNC). IEEE, pp.~1014--1020. \url{https://doi.org/10.1109/QCNC69040.2026.00172}
\item Zhang, X.-M., Li, T., Yuan, X., 2022. Quantum state preparation with optimal circuit depth: Implementations and applications. Phys. Rev.~Lett. 129, 230504. \url{https://doi.org/10.1103/physrevlett.129.230504}
\item Zhang, Y., Lu, K., Gao, Y., Wang, M., 2013. NEQR: A novel enhanced quantum representation of digital images. Quantum Inf. Process. 12, 2833--2860. \url{https://doi.org/10.1007/s11128-013-0567-z}
\end{list}}

\clearpage
\begin{center}
{\Large\bfseries Supplementary material\par}
\end{center}

\hypertarget{supplementary-note-1.-design-requirements-for-a-powered-bi-rads-comparison}{%
\section{Supplementary Note 1. Design requirements for a powered BI-RADS comparison}\label{supplementary-note-1.-design-requirements-for-a-powered-bi-rads-comparison}}

A powered comparison of the BI-RADS head-swap should meet the following requirements: the identical task and frozen patient-level test sets (pooled 462 rows, mass 233, calcification 229), one image crop per row, one decoder fixed before training, with split files released with SHA-256 checksums and the disjointness assertion released as a test; all four confound gates (geometry, metadata, batch or site, single covariates) with thresholds fixed in advance; qubit count, circuit depth and transpiled two-qubit gate count recorded before the run; a parameter-matched classical head at the quantum head's own budget; a prospective minimum detectable effect set against the headroom, with the study not run if the former exceeds the latter; the primary endpoint \(\eta\) = N\emph{(0.95, best classical) / N}(0.95, quantum) computed with a bootstrap 95\% confidence interval; a pre-specified stopping rule; paired Wilcoxon tests with Holm correction and the number of comparisons stated; at least 20 paired seeds with mean, SD and full distribution; and release with a DOI and a public protocol. Given the lesion-box geometry floor of the mass task, the relevant headroom for the minimum detectable effect on that task is about 0.12 rather than 1 − 0.7491 = 0.2509. Such a comparison is a new experiment with its own protocol and runner.

\hypertarget{supplementary-note-2.-a-quantum-data-benchmark-and-its-statistical-power}{%
\section{Supplementary Note 2. A quantum-data benchmark and its statistical power}\label{supplementary-note-2.-a-quantum-data-benchmark-and-its-statistical-power}}

The only result in this line of work obtained on data of quantum origin comes from a phase-recognition benchmark set in a hackathon. It is included because quantum data is the setting in which theory establishes learning separations (Huang et al., 2022), and because its design shows how such a benchmark should be powered.

The hidden test set had 40 items (12 easy, 10 medium, 10 hard, 8 impostors), so every per-stratum 95\% interval is roughly ±0.13 to ±0.34 wide; a hard-stratum score of 10/10 has an interval of {[}0.69, 1.00{]} and an impostor score of 4/8 has {[}0.16, 0.84{]}. The observed hard-stratum effect was \textbf{0.92 aggregated across copy budgets against approximately 0.76 for the best classical arm}, on 10 items per arm. For this effect (Cohen's h = 0.4504 (Cohen, 2013), normal approximation, \(\alpha\) = 0.05), a two-sided test needs \textbf{78 items per arm for 80\% power} (77.4 before rounding up), and 10 items per arm give \textbf{17\% power} (0.172); the one-sided values are 61 items (60.9) and 26\% (0.262) (hackathon\_power\_check.py). The calculation treats the two arms as independent groups; arms that answer the same items can be compared by a paired test, which may need fewer. The two-sided design is the appropriate one, because either arm can be ahead.

The result is therefore a well-posed hypothesis for a larger test set. Two elements of the benchmark are reusable: the open-set evaluation design with copies, strata and impostors; and a degenerate-abstainer rule, which flags a model that scores close to 1.00 on the impostor stratum and close to 0.20 on the hard stratum, the signature of rejecting almost everything rather than discriminating. A quantum-kernel arm on this benchmark showed that signature, so its impostor score reflects abstention. The benchmark reports are available to editors and reviewers on request.

\needspace{16\baselineskip}

\hypertarget{supplementary-tables}{%
\section{Supplementary tables}\label{supplementary-tables}}

\textbf{Supplementary Table 1.} Departures from the study protocols.

{\footnotesize\setstretch{1.0}\setlength{\tabcolsep}{3.5pt}\begin{longtable}[]{@{}
  >{\raggedright\arraybackslash\hspace{0pt}}p{(\columnwidth - 4\tabcolsep) * \real{0.0628}}
  >{\raggedright\arraybackslash\hspace{0pt}}p{(\columnwidth - 4\tabcolsep) * \real{0.4805}}
  >{\raggedright\arraybackslash\hspace{0pt}}p{(\columnwidth - 4\tabcolsep) * \real{0.4567}}@{}}
\toprule\noalign{}
\begin{minipage}[b]{\linewidth}\raggedright\hspace{0pt}
Item
\end{minipage} & \begin{minipage}[b]{\linewidth}\raggedright\hspace{0pt}
Departure
\end{minipage} & \begin{minipage}[b]{\linewidth}\raggedright\hspace{0pt}
Consequence
\end{minipage} \\
\midrule\noalign{}
\endhead
\bottomrule\noalign{}
\endlastfoot
D1 & Sweep grid: the protocol specified n ∈ \{25, 50, 100, 200, 400, 800, 1600, all\} lesions per task; 10/20/40/60/80/100\% of the training rows, masses and calcifications together (222 to 2,409 rows), were run & The two smallest protocol points (25 and 50 lesions) were not sampled \\
D2 & Primary endpoint \(\eta\) = N\emph{(best classical) / N}(quantum) with a bootstrap 95\% CI not computed & Secondary endpoints are reported; the stopping rule tied to \(\eta\) was not applied \\
D3 & Paired Wilcoxon test with Holm correction not run for Arm I & Win counts and mean differences are reported instead \\
D4 & Classical comparator set: one backbone (Arm I), one matched head plus two unimodal arms (Arm M), four controls (Arm R) & The protocol template was written for kernel studies; each design specifies its own comparators \\
D5 & No prospective power analysis in any arm & Parity results are reported as no difference detected \\
D6 & Split files of Arm M not released & The training, validation and test patients of Arm I are listed in the release, and the splits of Arm R follow from the code; the trainings of Arms I and M cannot be repeated independently \\
D7 & Seed count: protocol ≥ 20, realised 2 for Arm I & Arm I is reported descriptively \\
D8 & Arm M 20-seed protocol fixed after two single-seed pilot trials & The pilot trials did not agree on the sign of the AUROC difference (quantum 0.870 against 0.878 and 0.877 against 0.875); in both the Brier score favoured the classical head \\
D9 & Absolute Arm M performance differed between the single-seed pilot trial and the sweep (AUROC 0.875 and 0.6173; AUPRC 0.161 and 0.0304) & Arm M is read through paired differences within the sweep (Supplementary Table 3). Three explanations are open: stored fused values in the sweep, a trunk that was trained before the sweep only, and patients shared between the parts of the pilot split (Section 3.4 of the article) \\
D10 & Matched-budget replication and resolution analysis not covered by a prior protocol; the runs with the published layout of the quantum network were added on 27 December 2026 by rules written before them & Exploratory; the depth law is checked against the transpiled depth reported by Anthony et al.~(2026) for their full network at 512 × 512 (within 14\%) \\
D11 & Confound gates run after the trials: lesion-box geometry (0.6475) above its threshold of 0.60 and metadata (0.8710) above its threshold of about 0.50; acquisition metadata (0.5705) below 0.60, a threshold set afterwards; batch or site gate not run & Lesion-box geometry reported as a floor per task (Supplementary Tables 4 and 5) \\
D12 & Image crops of Arm I stored without breast side and view & 3,218 rows show 1,727 different crops (Section 2.1 of the article) \\
D13 & In trial 2 of Arm I the decoder differs between the two heads of every pair, three training settings differ between the arms (Supplementary Table 6), and the training score covers all 2,409 training rows at every fraction & Trial 2 gives a generalisation gap only at 100\%; the effects of a decoder and of the three settings are not isolated (Sections 2.1 and 3.3 of the article) \\
D14 & Programs of the trials of Arms I and M not archived; a runner built from an archived notebook did not reproduce the values of the mass task & Arm I is reported as a descriptive two-seed trial; the circuits are described from the checkpoints of trial 2 and the notebook (Arm I) and from the notes of a pilot trial (Arm M) \\
D15 & Parts of the plan for Arm I not carried out: merged BI-RADS categories, native-resolution patches for calcifications, a random-label control, a classical surrogate of the quantum feature map and a parameter-matched classical head & Arm I compares one quantum head with one classical head of similar size (14,551 and 16,066 trainable parameters outside the trunk in trial 2) on whole-lesion crops \\
D16 & One pair of runs of Arm I at 100\%, trained just before trial 2 with the same configuration, is not part of the tables & Reported in Section 3.3 of the article \\
\end{longtable}}

\needspace{11\baselineskip}

\textbf{Supplementary Table 2.} Modality ablation of Arm M, three arms at 20 seeds, classical head. AUROC is given as mean ± 95\% confidence-interval half-width; values are from the summary table of a separate run of the three arms at 20 seeds. Its fused arm repeats the classical arm of Table 6 of the article (AUROC 0.6164 against 0.6173).

{\footnotesize\setstretch{1.0}\setlength{\tabcolsep}{3.5pt}\begin{longtable}[]{@{}
  >{\raggedright\arraybackslash\hspace{0pt}}p{(\columnwidth - 8\tabcolsep) * \real{0.4094}}
  >{\raggedright\arraybackslash\hspace{0pt}}p{(\columnwidth - 8\tabcolsep) * \real{0.2517}}
  >{\raggedright\arraybackslash\hspace{0pt}}p{(\columnwidth - 8\tabcolsep) * \real{0.1130}}
  >{\raggedright\arraybackslash\hspace{0pt}}p{(\columnwidth - 8\tabcolsep) * \real{0.1130}}
  >{\raggedright\arraybackslash\hspace{0pt}}p{(\columnwidth - 8\tabcolsep) * \real{0.1130}}@{}}
\toprule\noalign{}
\begin{minipage}[b]{\linewidth}\raggedright\hspace{0pt}
Arm
\end{minipage} & \begin{minipage}[b]{\linewidth}\raggedright\hspace{0pt}
AUROC
\end{minipage} & \begin{minipage}[b]{\linewidth}\raggedright\hspace{0pt}
AUPRC
\end{minipage} & \begin{minipage}[b]{\linewidth}\raggedright\hspace{0pt}
Sens @ 90\% Spec
\end{minipage} & \begin{minipage}[b]{\linewidth}\raggedright\hspace{0pt}
Brier
\end{minipage} \\*
\midrule\noalign{}
\endhead
\bottomrule\noalign{}
\endlastfoot
Imaging only & 0.6194~±~0.0043 & 0.0331 & 0.2758 & 0.2458 \\*
Fused (imaging + clinical) & 0.6164~±~0.0044 & 0.0302 & 0.2026 & 0.2453 \\*
Clinical only & 0.5664~±~0.0066 & 0.0249 & 0.1199 & 0.2494 \\*
\end{longtable}}

\needspace{12\baselineskip}

\textbf{Supplementary Table 3.} Absolute performance of the Arm M classical arm in the single-seed pilot trial and in the 20-seed sweep (mean ± SD over seeds), from the run summaries. Three explanations of the difference are open (Section 3.4 of the article).

{\footnotesize\setstretch{1.0}\setlength{\tabcolsep}{3.5pt}\begin{longtable}[]{@{}
  >{\raggedright\arraybackslash\hspace{0pt}}p{(\columnwidth - 6\tabcolsep) * \real{0.5027}}
  >{\raggedright\arraybackslash\hspace{0pt}}p{(\columnwidth - 6\tabcolsep) * \real{0.1218}}
  >{\raggedright\arraybackslash\hspace{0pt}}p{(\columnwidth - 6\tabcolsep) * \real{0.2700}}
  >{\raggedright\arraybackslash\hspace{0pt}}p{(\columnwidth - 6\tabcolsep) * \real{0.1054}}@{}}
\toprule\noalign{}
\begin{minipage}[b]{\linewidth}\raggedright\hspace{0pt}
Metric, classical arm
\end{minipage} & \begin{minipage}[b]{\linewidth}\raggedright\hspace{0pt}
Single-seed trial
\end{minipage} & \begin{minipage}[b]{\linewidth}\raggedright\hspace{0pt}
20-seed sweep
\end{minipage} & \begin{minipage}[b]{\linewidth}\raggedright\hspace{0pt}
Gap, in sweep SDs
\end{minipage} \\*
\midrule\noalign{}
\endhead
\bottomrule\noalign{}
\endlastfoot
AUROC & 0.875 & 0.6173~±~0.0110 & 23.5 \\*
AUPRC & 0.161 & 0.0304~±~0.0030 & 44.1 \\*
Sensitivity at 90\% specificity & 0.6405 & 0.2056~±~0.0734 & 5.9 \\*
AUPRC lift over 2\% prevalence & 8.1× & 1.5× & --- \\*
\end{longtable}}

\needspace{16\baselineskip}

\textbf{Supplementary Table 4.} Confound gates on the official CBIS-DDSM training rows, macro-AUROC over the five BI-RADS classes, five-fold cross-validation grouped by patient. Thresholds of the protocol: mean macro-AUROC below 0.60 for geometry and for single covariates, about 0.50 for metadata. The threshold of 0.60 for the acquisition fields alone was set after the first run. Protocol gates were specified for the study; diagnostic gates used a class-balanced logistic regression (a linear learner, so values are lower bounds). Abnormality type is constant within a single pool and is not reported per pool; descriptors that do not exist in a pool were skipped.

{\footnotesize\setstretch{1.0}\setlength{\tabcolsep}{3.5pt}\begin{longtable}[]{@{}
  >{\raggedright\arraybackslash\hspace{0pt}}p{(\columnwidth - 10\tabcolsep) * \real{0.4216}}
  >{\raggedright\arraybackslash\hspace{0pt}}p{(\columnwidth - 10\tabcolsep) * \real{0.0659}}
  >{\raggedright\arraybackslash\hspace{0pt}}p{(\columnwidth - 10\tabcolsep) * \real{0.1466}}
  >{\raggedright\arraybackslash\hspace{0pt}}p{(\columnwidth - 10\tabcolsep) * \real{0.0909}}
  >{\raggedright\arraybackslash\hspace{0pt}}p{(\columnwidth - 10\tabcolsep) * \real{0.0909}}
  >{\raggedright\arraybackslash\hspace{0pt}}p{(\columnwidth - 10\tabcolsep) * \real{0.1841}}@{}}
\toprule\noalign{}
\begin{minipage}[b]{\linewidth}\raggedright\hspace{0pt}
Gate
\end{minipage} & \begin{minipage}[b]{\linewidth}\raggedright\hspace{0pt}
Pool
\end{minipage} & \begin{minipage}[b]{\linewidth}\raggedright\hspace{0pt}
Rows / patients
\end{minipage} & \begin{minipage}[b]{\linewidth}\raggedright\hspace{0pt}
Mean macro-AUROC
\end{minipage} & \begin{minipage}[b]{\linewidth}\raggedright\hspace{0pt}
SD over folds
\end{minipage} & \begin{minipage}[b]{\linewidth}\raggedright\hspace{0pt}
Status
\end{minipage} \\
\midrule\noalign{}
\endhead
\bottomrule\noalign{}
\endlastfoot
geometry only (protocol) & all & 2,838 / 1,243 & 0.6475 & 0.0181 & fail \\
metadata only (protocol) & all & 2,838 / 1,243 & 0.8710 & 0.0161 & fail \\
single covariate: abnormality type (protocol) & all & 2,838 / 1,243 & 0.6287 & 0.0148 & fail \\
single covariate: breast density (protocol) & all & 2,838 / 1,243 & 0.5776 & 0.0166 & pass \\
single covariate: calc distribution (protocol) & all & 2,838 / 1,243 & 0.5503 & 0.0172 & pass \\
single covariate: calc type (protocol) & all & 2,838 / 1,243 & 0.6736 & 0.0196 & fail \\
single covariate: image view (protocol) & all & 2,838 / 1,243 & 0.5065 & 0.0053 & pass \\
single covariate: left or right breast (protocol) & all & 2,838 / 1,243 & 0.5110 & 0.0297 & pass \\
single covariate: mass margins (protocol) & all & 2,838 / 1,243 & 0.6755 & 0.0204 & fail \\
single covariate: mass shape (protocol) & all & 2,838 / 1,243 & 0.6332 & 0.0147 & fail \\
single covariate: roi aspect (protocol) & all & 2,838 / 1,243 & 0.5209 & 0.0093 & pass \\
single covariate: roi height (protocol) & all & 2,838 / 1,243 & 0.6687 & 0.0180 & fail \\
single covariate: roi width (protocol) & all & 2,838 / 1,243 & 0.6514 & 0.0258 & fail \\
single covariate: subtlety (protocol) & all & 2,838 / 1,243 & 0.6003 & 0.0291 & fail \\
geometry only (diagnostic) & calc & 1,533 / 602 & 0.6956 & 0.0423 & fail \\
geometry only (diagnostic) & mass & 1,305 / 686 & 0.6284 & 0.0468 & fail \\
metadata acquisition only (diagnostic) & all & 2,838 / 1,243 & 0.5705 & 0.0297 & pass \\
metadata lesion descriptors only (diagnostic) & all & 2,838 / 1,243 & 0.8683 & 0.0203 & diagnostic (high) \\
single covariate: breast density (diagnostic) & calc & 1,533 / 602 & 0.5594 & 0.0544 & pass \\
single covariate: breast density (diagnostic) & mass & 1,305 / 686 & 0.5498 & 0.0449 & pass \\
single covariate: calc distribution (diagnostic) & calc & 1,533 / 602 & 0.5973 & 0.0166 & pass \\
single covariate: calc type (diagnostic) & calc & 1,533 / 602 & 0.8041 & 0.0430 & fail \\
single covariate: image view (diagnostic) & calc & 1,533 / 602 & 0.5055 & 0.0050 & pass \\
single covariate: image view (diagnostic) & mass & 1,305 / 686 & 0.5104 & 0.0128 & pass \\
single covariate: left or right breast (diagnostic) & calc & 1,533 / 602 & 0.5022 & 0.0389 & pass \\
single covariate: left or right breast (diagnostic) & mass & 1,305 / 686 & 0.5067 & 0.0257 & pass \\
single covariate: mass margins (diagnostic) & mass & 1,305 / 686 & 0.7955 & 0.0123 & fail \\
single covariate: mass shape (diagnostic) & mass & 1,305 / 686 & 0.6847 & 0.0404 & fail \\
single covariate: roi aspect (diagnostic) & calc & 1,533 / 602 & 0.5139 & 0.0247 & pass \\
single covariate: roi aspect (diagnostic) & mass & 1,305 / 686 & 0.4884 & 0.0139 & pass \\
single covariate: roi height (diagnostic) & calc & 1,533 / 602 & 0.7000 & 0.0308 & fail \\
single covariate: roi height (diagnostic) & mass & 1,305 / 686 & 0.6358 & 0.0596 & fail \\
single covariate: roi width (diagnostic) & calc & 1,533 / 602 & 0.6804 & 0.0365 & fail \\
single covariate: roi width (diagnostic) & mass & 1,305 / 686 & 0.6269 & 0.0528 & fail \\
single covariate: subtlety (diagnostic) & calc & 1,533 / 602 & 0.6720 & 0.0549 & fail \\
single covariate: subtlety (diagnostic) & mass & 1,305 / 686 & 0.5706 & 0.0122 & pass \\
\end{longtable}}

\needspace{21\baselineskip}

\textbf{Supplementary Table 5.} Arm I test macro-AUROC per task and arm over the 24 cells of each task (6 fractions × 2 seeds × 2 trials), against the lesion-box geometry floor of the task. Floors are cross-validated on the official CBIS-DDSM training rows and arm values come from the test sets of the trials, so the comparison is indicative.

{\scriptsize\setstretch{1.0}\setlength{\tabcolsep}{2.6pt}\begin{longtable}[]{@{}
  >{\raggedright\arraybackslash\hspace{0pt}}p{(\columnwidth - 18\tabcolsep) * \real{0.1670}}
  >{\raggedright\arraybackslash\hspace{0pt}}p{(\columnwidth - 18\tabcolsep) * \real{0.1207}}
  >{\raggedright\arraybackslash\hspace{0pt}}p{(\columnwidth - 18\tabcolsep) * \real{0.0744}}
  >{\raggedright\arraybackslash\hspace{0pt}}p{(\columnwidth - 18\tabcolsep) * \real{0.0862}}
  >{\raggedright\arraybackslash\hspace{0pt}}p{(\columnwidth - 18\tabcolsep) * \real{0.0862}}
  >{\raggedright\arraybackslash\hspace{0pt}}p{(\columnwidth - 18\tabcolsep) * \real{0.0862}}
  >{\raggedright\arraybackslash\hspace{0pt}}p{(\columnwidth - 18\tabcolsep) * \real{0.1088}}
  >{\raggedright\arraybackslash\hspace{0pt}}p{(\columnwidth - 18\tabcolsep) * \real{0.0981}}
  >{\raggedright\arraybackslash\hspace{0pt}}p{(\columnwidth - 18\tabcolsep) * \real{0.0981}}
  >{\raggedright\arraybackslash\hspace{0pt}}p{(\columnwidth - 18\tabcolsep) * \real{0.0744}}@{}}
\toprule\noalign{}
\begin{minipage}[b]{\linewidth}\raggedright\hspace{0pt}
Task
\end{minipage} & \begin{minipage}[b]{\linewidth}\raggedright\hspace{0pt}
Arm
\end{minipage} & \begin{minipage}[b]{\linewidth}\raggedright\hspace{0pt}
Cells
\end{minipage} & \begin{minipage}[b]{\linewidth}\raggedright\hspace{0pt}
Mean
\end{minipage} & \begin{minipage}[b]{\linewidth}\raggedright\hspace{0pt}
Min
\end{minipage} & \begin{minipage}[b]{\linewidth}\raggedright\hspace{0pt}
Max
\end{minipage} & \begin{minipage}[b]{\linewidth}\raggedright\hspace{0pt}
Geometry floor
\end{minipage} & \begin{minipage}[b]{\linewidth}\raggedright\hspace{0pt}
Mean − floor
\end{minipage} & \begin{minipage}[b]{\linewidth}\raggedright\hspace{0pt}
Max − floor
\end{minipage} & \begin{minipage}[b]{\linewidth}\raggedright\hspace{0pt}
Cells at or below floor
\end{minipage} \\*
\midrule\noalign{}
\endhead
\bottomrule\noalign{}
\endlastfoot
Calcification & Classical head & 24 & 0.7747 & 0.6856 & 0.8561 & 0.6956 & +0.0790 & +0.1605 & 1 \\*
Calcification & Hybrid quantum head & 24 & 0.7589 & 0.6824 & 0.8384 & 0.6956 & +0.0633 & +0.1428 & 2 \\*
Mass & Classical head & 24 & 0.7001 & 0.6349 & 0.7417 & 0.6284 & +0.0717 & +0.1133 & 0 \\*
Mass & Hybrid quantum head & 24 & 0.6834 & 0.6273 & 0.7491 & 0.6284 & +0.0550 & +0.1208 & 1 \\*
Pooled & Classical head & 24 & 0.7580 & 0.6816 & 0.7966 & 0.6475 & +0.1105 & +0.1490 & 0 \\*
Pooled & Hybrid quantum head & 24 & 0.7426 & 0.6868 & 0.7830 & 0.6475 & +0.0950 & +0.1355 & 0 \\*
\end{longtable}}

\needspace{37\baselineskip}

\textbf{Supplementary Table 6.} Arm I, trial 2: what stands behind the ResNet50 trunk in each arm, and the training settings, read from the 26 checkpoint files (the 24 runs of the tables and the further pair of Section 3.3 of the article). The configuration is the same in all files. Settings that differ between the arms are in bold.

{\footnotesize\setstretch{1.0}\setlength{\tabcolsep}{3.5pt}\begin{longtable}[]{@{}
  >{\raggedright\arraybackslash\hspace{0pt}}p{(\columnwidth - 4\tabcolsep) * \real{0.3308}}
  >{\raggedright\arraybackslash\hspace{0pt}}p{(\columnwidth - 4\tabcolsep) * \real{0.3232}}
  >{\raggedright\arraybackslash\hspace{0pt}}p{(\columnwidth - 4\tabcolsep) * \real{0.3459}}@{}}
\toprule\noalign{}
\begin{minipage}[b]{\linewidth}\raggedright\hspace{0pt}
Item
\end{minipage} & \begin{minipage}[b]{\linewidth}\raggedright\hspace{0pt}
Quantum arm
\end{minipage} & \begin{minipage}[b]{\linewidth}\raggedright\hspace{0pt}
Classical arm
\end{minipage} \\
\midrule\noalign{}
\endhead
\bottomrule\noalign{}
\endlastfoot
Head & circuit on 11 qubits, 12 angles & three one-dimensional convolutions (16, 16 and 1 channels; kernel sizes 7, 5 and 3) with normalisation layers, 1,527 parameters \\
Output of the head & 11 values & 11 values \\
Layers for the four ordinal sub-problems (11 → 128 → 64 → 4) & 10,308 parameters & 10,308 parameters \\
Layers for the five classes (11 → 128 → 5) & 2,437 parameters & 2,437 parameters \\
Layers for the lesion type (11 → 128 → 2) & 1,794 parameters & 1,794 parameters \\
Trainable parameters outside the trunk & 14,551 & 16,066 \\
Learning rate of the circuit & \({2\times10^{-3}}\) & --- \\
Learning rate of the classical layers & \(10^{-3}\) & \(10^{-3}\) \\
Learning rate of the trained part of the trunk & \({2\times10^{-5}}\) & \({2\times10^{-5}}\) \\
Exponent of the class-balanced sampling & \textbf{1.0} & \textbf{0.7} \\
Label smoothing & \textbf{0} & \textbf{0.03} \\
Weight of the cross-entropy loss & \textbf{0.45} & \textbf{0.25} \\
Batch size; weight decay & 64; \(10^{-4}\) & 64; \(10^{-4}\) \\
Epochs, at most; epochs without improvement before the stop & 24; 9 & 24; 9 \\
Epochs run in the 24 runs of the tables & 19 to 24 & 18 to 24 \\
Model kept & epoch with the highest macro-F1 on the 347 validation rows & the same \\
Decoder & highest macro-F1 on the validation rows & the same \\
\end{longtable}}

\needspace{13\baselineskip}

\textbf{Supplementary Table 7.} Arm R, first layout of the quantum network (convolution on separate pairs, 33 two-qubit gates): paired differences of the two classical controls of Table 8 of the article, 20 repetitions, identical splits.

{\footnotesize\setstretch{1.0}\setlength{\tabcolsep}{3.5pt}\begin{longtable}[]{@{}
  >{\raggedright\arraybackslash\hspace{0pt}}p{(\columnwidth - 10\tabcolsep) * \real{0.0569}}
  >{\raggedright\arraybackslash\hspace{0pt}}p{(\columnwidth - 10\tabcolsep) * \real{0.1354}}
  >{\raggedright\arraybackslash\hspace{0pt}}p{(\columnwidth - 10\tabcolsep) * \real{0.2958}}
  >{\raggedright\arraybackslash\hspace{0pt}}p{(\columnwidth - 10\tabcolsep) * \real{0.1945}}
  >{\raggedright\arraybackslash\hspace{0pt}}p{(\columnwidth - 10\tabcolsep) * \real{0.1354}}
  >{\raggedright\arraybackslash\hspace{0pt}}p{(\columnwidth - 10\tabcolsep) * \real{0.1820}}@{}}
\toprule\noalign{}
\begin{minipage}[b]{\linewidth}\raggedright\hspace{0pt}
N
\end{minipage} & \begin{minipage}[b]{\linewidth}\raggedright\hspace{0pt}
Avg-pool + LR (50p) − QCNN
\end{minipage} & \begin{minipage}[b]{\linewidth}\raggedright\hspace{0pt}
95\% CI
\end{minipage} & \begin{minipage}[b]{\linewidth}\raggedright\hspace{0pt}
paired p
\end{minipage} & \begin{minipage}[b]{\linewidth}\raggedright\hspace{0pt}
Matched CNN (56p) − QCNN
\end{minipage} & \begin{minipage}[b]{\linewidth}\raggedright\hspace{0pt}
paired p
\end{minipage} \\*
\midrule\noalign{}
\endhead
\bottomrule\noalign{}
\endlastfoot
20 & +0.034524 & {[}+0.013067, +0.055981{]} & \({3.232838\times10^{-3}}\) & −0.036310 & \({5.963457\times10^{-2}}\) \\*
40 & +0.051190 & {[}+0.036383, +0.065998{]} & \({7.201266\times10^{-7}}\) & −0.067262 & \({1.153172\times10^{-5}}\) \\*
80 & +0.065476 & {[}+0.051185, +0.079767{]} & \({1.029274\times10^{-8}}\) & −0.035119 & \({9.636728\times10^{-5}}\) \\*
160 & +0.088095 & {[}+0.071390, +0.104800{]} & \({1.048728\times10^{-9}}\) & −0.042262 & \({8.121184\times10^{-6}}\) \\*
294 & +0.097024 & {[}+0.087583, +0.106464{]} & \({8.442750\times10^{-15}}\) & −0.046429 & \({6.081434\times10^{-7}}\) \\*
\end{longtable}}

\begin{figure}[H]
\centering
\includegraphics[width=\linewidth,height=0.58\textheight,keepaspectratio]{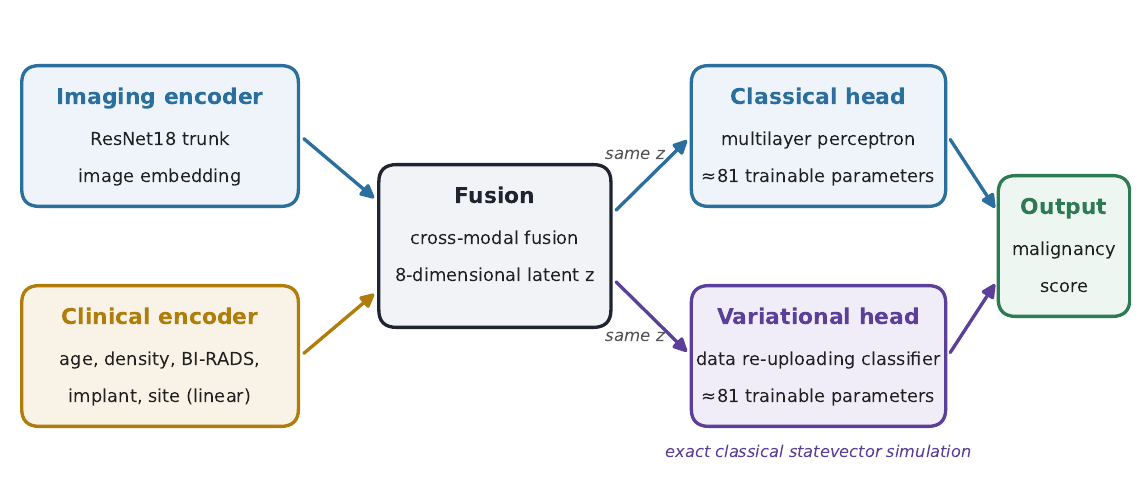}
\caption*{\textbf{Supplementary Figure 1.} The controlled head-swap of Arm M, schematically. A ResNet18 imaging embedding and a linear encoding of the clinical fields are fused cross-modally to an 8-dimensional latent, which feeds two decision heads differing only at the end: a classical multilayer perceptron and a data-reuploading variational classifier, parameter-matched at approximately 81 trainable parameters each. Imaging-only and clinical-only arms use the same splits and seeds. The stored features, the splits and the seeds are shared; by an analysis of the sweep, the clinical encoder and the fusion layer kept their start values for both heads (Section 2.2 of the article). The variational head is an exact classical statevector simulation with the PennyLane default.qubit device (Bergholm et al., 2022).}
\end{figure}

\section*{References of the supplementary material}
{\small\setstretch{1.0}\begin{list}{}{\setlength{\leftmargin}{1.6em}\setlength{\itemindent}{-1.6em}\setlength{\itemsep}{2pt}\setlength{\parsep}{0pt}}
\item Anthony, L., Burov, A., Piro, N., Dal Peraro, M., Javerzac, C., 2026. Experimental evidence of generalization in quantum machine learning in small-data regime. arXiv:2609.24666v1 {[}preprint{]}. \url{https://doi.org/10.48550/arXiv.2609.24666}
\item Bergholm, V., Izaac, J., Schuld, M., Gogolin, C., Ahmed, S., Ajith, V., Alam, M.S., Alonso-Linaje, G., AkashNarayanan, B., Asadi, A., Arrazola, J.M., Azad, U., Banning, S., Blank, C., Bromley, T.R., Cordier, B.A., Ceroni, J., Delgado, A., Di Matteo, O., Dusko, A., Garg, T., Guala, D., Hayes, A., Hill, R., Ijaz, A., Isacsson, T., Ittah, D., Jahangiri, S., Jain, P., Jiang, E., Khandelwal, A., Kottmann, K., Lang, R.A., Lee, C., Loke, T., Lowe, A., McKiernan, K., Meyer, J.J., Montañez-Barrera, J.A., Moyard, R., Niu, Z., O'Riordan, L.J., Oud, S., Panigrahi, A., Park, C.-Y., Polatajko, D., Quesada, N., Roberts, C., Sá, N., Schoch, I., Shi, B., Shu, S., Sim, S., Singh, A., Strandberg, I., Soni, J., Száva, A., Thabet, S., Vargas-Hernández, R.A., Vincent, T., Vitucci, N., Weber, M., Wierichs, D., Wiersema, R., Willmann, M., Wong, V., Zhang, S., Killoran, N., 2022. PennyLane: automatic differentiation of hybrid quantum-classical computations. arXiv:1811.04968 {[}preprint{]}. \url{https://doi.org/10.48550/arXiv.1811.04968}
\item Cohen, J., 2013. Statistical Power Analysis for the Behavioral Sciences. Routledge. \url{https://doi.org/10.4324/9780203771587}
\item Huang, H.-Y., Broughton, M., Cotler, J., Chen, S., Li, J., Mohseni, M., Neven, H., Babbush, R., Kueng, R., Preskill, J., McClean, J.R., 2022. Quantum advantage in learning from experiments. Science 376, 1182--1186. \url{https://doi.org/10.1126/science.abn7293}
\end{list}}

\end{document}